%% file: main-higher-eprint.tex
\documentclass[a4paper,oneside, 12pt,openright]{mythesis}

\def\preview{1} 

\ifnum\preview=1

\fi

\mathchardef\hyph="2D
\mathchardef\hyphen="2D

\input{macros/all-packages.tex}
\input{macros/all-macros.tex}

\input{macros/acronyms.tex}
\input{macros/higher-macro.tex}

\renewcommand{\cite}[2][]{\autocite[#1]{#2}}
\usepackage{chngcntr}
\usepackage{amsthm}

\titleformat{\chapter}  {\raggedright\normalfont\huge\bfseries}{\thechapter}{1em}{}
\titleformat{\section}  {\raggedright\normalfont\Large\bfseries}{\thesection}{1em}{}
\titleformat{\subsection} {\raggedright\normalfont\normalsize\bfseries}{\thesubsection}{1em}{}
\titleformat{\subsubsection} {\raggedright\normalfont\normalsize\bfseries}{\thesubsubsection}{1em}{}

\begin{document}

\renewcommand{\thesection}{\arabic{section}}
\renewcommand{\thesubsection}{\arabic{section}.\arabic{subsection}}
\renewcommand{\thesubsubsection}{\arabic{section}.\arabic{subsection}.\arabic{subsubsection}}
\renewcommand{\thefigure}{\arabic{figure}}
\renewcommand{\thetable}{\arabic{table}}
\renewcommand{\thetheorem}{\arabic{theorem}}
\renewcommand{\thedefinition}{\arabic{definition}}
\renewcommand{\thelemma}{\arabic{lemma}}
\renewcommand{\thecorollary}{\arabic{corollary}}
\renewcommand{\theproblem}{\arabic{problem}}
\renewcommand{\theremark}{\arabic{remark}}

\selectlanguage{american}

\newgeometry{top=24.75mm,bottom=48.51mm,left=26.25mm,right=26.25mm,footskip=12mm}

\cleardoublepage
\thispagestyle{empty}
\fancyhead[LE]{\textit{L. Scheu-Hachtel, J.Zalonis}}
\fancyhead[RO]{\nouppercase{\textit{\leftmark}}}

\ptitle{Enjoying the High: One-Time Multi-Input Functional Encryption for Polynomials}
\pauthors{
	Linda Scheu-Hachtel,
	Jasmin Zalonis
}
\pinstitutes{
	University of Mannheim \\
	Mannheim, Germany
}
\input{paper/abstract}
\input{paper/introduction}
\input{paper/to}

\input{paper/preliminaries}

\input{paper/pfh-ot-mife}

\input{paper/ph-security}
\input{paper/ddh-als}
\input{paper/experiments}

\printbibliography[heading=subbibliography]

\begin{subappendices}

	\setcounter{section}{0}                
	\renewcommand{\thesection}{\Alph{section}}
	\renewcommand{\thesubsection}{\Alph{section}.\arabic{subsection}}

\input{paper/ddh-als-plain.tex}
\input{paper/ddh-mife-proof.tex}
\input{paper/fig-sparse}

\end{subappendices}

\end{document}

%% file: macros/all-packages.tex
\usepackage[utf8]{inputenc} 

\usepackage[style=alphabetic,sorting=anyt,sortcites=true,
    backend=biber, 
    natbib=true,backref=true,backrefstyle=none,maxcitenames=10,maxbibnames=10,minalphanames=4,maxalphanames=4,refsection=part,bibwarn=false]{biblatex}

\DeclareBibliographyCategory{cited}
\AtEveryCitekey{\addtocategory{cited}{\thefield{entrykey}}}

\renewcommand{\cite}[2][]{\autocite[#1]{#2}}

\usepackage{pgfplots}
\pgfplotsset{compat = newest}

\usepackage{framed}
\usepackage{multirow}
\usepackage{subcaption}
\usepackage{pgfplotstable}

\usepackage{amsmath,amssymb,amsfonts} 
\usepackage[dvipsnames,x11names]{xcolor}

\usepackage[%
    colorlinks= true,           
    breaklinks= true,           
    bookmarks = true,           
    linktoc = all               
] {hyperref}

\hypersetup{colorlinks,urlcolor=umaMainBlue,linkcolor=umaMainBlue,citecolor=umaWimDeepTeal}
\usepackage{url}

\usepackage{stmaryrd}
\SetSymbolFont{stmry}{bold}{U}{stmry}{m}{n}
\usepackage[pass]{geometry} 

\usepackage[T1]{fontenc}
\usepackage{lmodern}
\usepackage[final]{microtype}

\usepackage[american, ngerman]{babel}
\emergencystretch=\maxdimen
\usepackage{graphicx}
\usepackage{nicodemus}
\usepackage{eso-pic}
\usepackage{nicefrac}
\usepackage{tikz}
\usetikzlibrary{calc,shapes,positioning,arrows,backgrounds,math,fit}
\usepackage{tikzpeople}
\usepackage{rotating}
\usepackage{pdflscape}
\usepackage[%
    obeyFinal                   
]%
{todonotes}                 
\definecolor{notesColor}{cmyk}{.51, .23, 0, 0}
\presetkeys{todonotes}{color=notesColor, size=\small}{}

\usepackage{makecell}

\usepackage{import}
\usepackage{pdfpages}

\usepackage{booktabs}

\usepackage{enumitem}
\setitemize{topsep=4pt,itemsep=4pt}
\setlist{nolistsep}

\usepackage{xspace}

\usepackage{bm}

\usepackage{titlesec}
\usepackage{fmtcount}

\renewcommand\thefigure{\arabic{figure}}
\renewcommand\thetable{\arabic{table}}

\usepackage{etoolbox}

\usepackage[titles]{tocloft}
\newcommand{\nocontentsline}[3]{}
\newcommand{\tocless}[2]{\bgroup\let\addcontentsline=\nocontentsline#1{#2}\egroup}
\makeatletter
\@addtoreset{table}{chapter}
\@addtoreset{figure}{chapter}
\@addtoreset{definition}{chapter}
\@addtoreset{corollary}{chapter}
\@addtoreset{lemma}{chapter}
\@addtoreset{theorem}{chapter}
\renewcommand{\tikzpeople@alice@painthair}{\tikzpeople@person@paintfemalehair}
\makeatother

\usepackage[bibliography=common,appendix=append]{apxproof}
\usepackage{appendix}

\usepackage{array}

\DeclareMathAlphabet{\mathsc}{OT1}{cmr}{m}{sc}

\usepackage{newfloat}
\usepackage{caption}

\renewcommand\thefigure{\arabic{figure}} 
\usepackage{adjustbox}

\usepackage{fancyhdr}
\fancyheadoffset{0pt}

\usepackage{totcount}

\newtotcounter{notecount}

\newlength{\myl}
\newcommand{\linecom}[3]{
    \settowidth{\myl}{#1}
    \setlength{\myl}{#2-\the\myl-1cm}
    #1\hspace{\myl}$\sslash$#3}

\usepackage{chngcntr}

\usepackage[strings]{underscore}

\def\orcid#1{\kern.08em\href{https://orcid.org/#1}{\protect\includegraphics[keepaspectratio,width=0.7em]{ORCIDiD_icon.png}}}

\usepackage{pifont}

\expandafter\def\csname ver@etex.sty\endcsname{}
\usepackage[adversary,advantage,asymptotics,keys,lambda,landau,mm,operators,sets]{cryptocode}

\usepackage[normalem]{ulem}
\usepackage{tablefootnote}

\usepackage{braket}
\usepackage[capitalise,noabbrev]{cleveref}
\expandafter\def\csname ver@etex.sty\endcsname{}
\usepackage[adversary,advantage,asymptotics,keys,lambda,landau,mm,operators,sets]{cryptocode}

\usepackage{textpos}

\usepackage{spreadtab}
\usepackage{fp}

\usepackage{orcidlink}

\usepackage{tabularx}
\usepackage{tabularray}
\usepackage{slashbox}
\usepackage{multirow}

\usepackage{listings}
\usepackage{minted}

\AtEndPreamble{\RequirePackage[capitalise]{cleveref}}

\usepackage[flushleft]{threeparttable}

\DeclareMathAlphabet{\mathsc}{OT1}{cmr}{m}{sc}

\usepackage{calc}

\usepackage{setspace}

\usepackage{changepage}

\usepackage{csquotes}

\definecolor{notesColor}{cmyk}{.51, .23, 0, 0}
\definecolor{myColor}{cmyk}{0.5, 0.0, 0.5, 0.2}
\definecolor{umaMainBlue}{cmyk}{1.00, 0.60, 0.10, 0.60}
\definecolor{umaWimDeepTeal}{cmyk}{0.75, 0.30, 0.45, 0.05}
\definecolor{umaMainRed}{cmyk}{0.0, 0.583, 0.599, 0.247}

\colorlet[named]{theoremboxescolor}{lightgray!25}
\colorlet[named]{theoremheadlinecolor}{umaWimDeepTeal!25}
\colorlet[named]{listsoftocrefcolor}{umaMainBlue}  
\colorlet[named]{boxcolor}{umaMainBlue!10}

\usepackage{acro}
\usepackage{ltablex}

\let\cryptocodeprocedure\procedure
\let\procedure\relax
\usepackage[figure,plain]{algorithm2e}        

\let\procedure\cryptocodeprocedure
\makeatletter
\newsavebox{\oracleboxcontent}
\newenvironment{oraclebox}[1][]
{\algocf@seteveryparnl{\relax}\begin{lrbox}{\oracleboxcontent}\begin{minipage}{\dimexpr\hsize-2\fboxsep-2\fboxrule\relax}\leftskip\algomargin\setlength{\parskip}{0.2em}\linespread{1.1}\selectfont\algocf@seteveryparnl{#1}}
{\end{minipage}\end{lrbox}\noindent\fbox{\usebox{\oracleboxcontent}}\par}
\makeatother
\let\oldnl\nl
\newcommand{\nonl}{\renewcommand{\nl}{\let\nl\oldnl}}
\SetAlgorithmName{Figure}{figure}{List of Figures}
\SetAlgoNoLine
\LinesNotNumbered
\DontPrintSemicolon
\SetAlgoNlRelativeSize{-1}
\SetNlSty{}{}{\,:}
\SetNlSkip{0.4em}
\SetAlFnt{\small}
\renewcommand{\KwRet}{\textbf{return}\ }
\newcommand{\oraclehead}[1]{\setcounter{AlgoLine}{0}\nonl\hspace*{-\algomargin}#1\;\vspace{0.1\baselineskip}\hrule\vspace{0.3\baselineskip}}

%% file: macros/all-macros.tex
\newcommand{\ptitle}[1]{
    \begin{center}
        \Large \bfseries\boldmath #1 \vskip .8cm
    \end{center}
}
\newcommand{\pauthors}[1]{
    \begin{center}
        #1
    \end{center}
}
\newcommand{\pinstitutes}[1]{
    \begin{center}
        \small #1 \vskip .8cm
    \end{center}
}

\newtheorem{definition}{Definition}[chapter]
\newtheorem{theorem}{Theorem}[chapter]
\newtheorem{lemma}[theorem]{Lemma}

\crefname{problem}{Problem}{Problems}
\Crefname{problem}{Problem}{Problems}
\crefname{construction}{construction}{constructions}
\Crefname{construction}{Construction}{Constructions}

\newtheorem{remark}{Remark}[chapter]
\newtheorem{construction}{Construction}

\renewcommand\thefigure{\arabic{figure}} 
\renewcommand{\thetable}{\thechapter.\arabic{table}}
\renewcommand{\thefigure}{\thechapter.\arabic{figure}}

\ifdefined\eprint
    \AtEndEnvironment{proof}{\phantom{}\qed}
\fi

\makeatletter
\newcommand*{\centerfloat}{%
    \parindent \z@
    \leftskip \z@ \@plus 1fil \@minus \textwidth
    \rightskip\leftskip
    \parfillskip \z@skip}
\makeatother

\newcommand{\N}{\mathbb{N}}                        
\newcommand{\Z}{\ensuremath{\mathbb{Z}}\xspace} 
\newcommand{\R}{\ensuremath{\mathbb{R}}\xspace} 
\newcommand{\ie}{i.e. }
\newcommand{\eg}{e.g. }

\ExplSyntaxOn
\NewDocumentCommand{\definealphabet}{mmmm}{
  \int_step_inline:nnn{ `#3 }{ `#4 }{
    \cs_new_protected:cpx{ #1 \char_generate:nn{ ##1 }{ 11 }}{
      \exp_not:N #2 { \char_generate:nn{ ##1 }{ 11 }}
    }
  }
}
\ExplSyntaxOff
\definealphabet{c}{\mathcal}{A}{Z}
\definealphabet{b}{\mathbf}{A}{Z}
\definealphabet{s}{\mathsf}{A}{Z}
\definealphabet{mf}{\mathfrak}{A}{Z}
\definealphabet{mf}{\mathfrak}{a}{z}

\renewcommand{\pp}{\ensuremath{\mathsf{pp}}\xspace}
\newcommand{\msk}{\ensuremath{\mathsf{msk}}\xspace}
\newcommand{\mpk}{\ensuremath{\mathsf{mpk}}\xspace}
\newcommand{\pek}{\ensuremath{\mathsf{MPK}}\xspace}
\newcommand{\ek}{\ensuremath{\mathsf{ek}}\xspace}

\newcommand{\eki}{\ensuremath{\ek_i}\xspace}

\newcommand{\ct}{\ensuremath{\mathsf{CT}}\xspace}
\renewcommand{\ct}{\ensuremath{\mathsf{ct}}\xspace}
\newcommand{\dk}{\ensuremath{\mathsf{DK}}\xspace}
\renewcommand{\dk}{\ensuremath{\mathsf{dk}}\xspace}

\newcommand{\indexi}{\cI}
\newcommand{\indexj}{\cJ}

\newcommand{\veci}{\ensuremath{I}}
\newcommand{\vecj}{\ensuremath{J}}
\newcommand{\veck}{\ensuremath{K}}
\newcommand{\vecl}{\ensuremath{L}}

\newcommand{\fe}{\ensuremath{\mathsf{FE}}\xspace}
\newcommand{\setup}{\ensuremath{\mathsf{Setup}}\xspace}
\newcommand{\enc}{\ensuremath{\mathsf{Enc}}\xspace}
\newcommand{\keygen}{\ensuremath{\mathsf{KeyGen}}\xspace}
\newcommand{\dec}{\ensuremath{\mathsf{Dec}}\xspace}

\newcommand{\mife}{\ensuremath{\mathsf{MIFE}}\xspace}

\newcommand{\scalar}[2]{\ensuremath{\langle#1 , #2\rangle }}
\renewcommand{\scalar}[2]{\ensuremath{\langle #1 , #2 \rangle}}

\renewcommand{\vec}[1]{\ensuremath{\boldsymbol{#1}}\xspace}

\newcommand{\x}{\ensuremath{\vec{x}}\xspace}

\newcommand{\pub}{\ensuremath{\mathsf{Pub}}\xspace}
\newcommand{\priv}{\ensuremath{\mathsf{Priv}}\xspace}

\newcommand{\bs}[1]{\ensuremath{\boldsymbol{#1}}\xspace} 

\newcommand{\xb}{\vec x}
\newcommand{\yb}{\vec y}

\newcommand{\mask}{\zeta}
\newcommand{\maskf}{\alpha}
\newcommand{\numCl}{n}
\newcommand{\attr}{\ensuremath{m}}
\newcommand{\coeff}{c}

\newcommand{\degree}{D}
\newcommand{\group}{\ensuremath{\mathbb{G}}}

\newcommand{\gspace}[2]{\llbracket #1 \rrbracket_{#2}}
\newcommand{\fhspace}[1]{\gspace{#1}{\mathsf{ph}}}

\newcommand{\nm}{[\numCl]\times[\attr]}
\newcommand{\ordernm}[1]{(\nm)^{#1}_{\leq}}
\newcommand{\sortpriv}[2]{\Lambda_{\priv, #1}^{#2}}

\renewcommand{\advantage}{\ensuremath{\textsf{Adv}}\xspace}
\renewcommand{\secparam}{\ensuremath{\lambda}\xspace} 			     
\newcommand\sep{\secparam}

\renewcommand{\negl}{\ensuremath{\mathsf{negl}}\xspace}

\newcommand{\oracle}{\ensuremath{\mathcal{O}}}

\newcommand{\MS}{\ensuremath{\mathcal{MS}}\xspace}

\newcommand\adm{\mathsf{adm}}

\newcommand{\ot}{\ensuremath{\mathsf{ot}}\xspace}

\newcommand{\fh}{\ensuremath{\mathsf{fh}}\xspace}

\newcommand{\pfh}{\ensuremath{\mathsf{pfh}}\xspace}

\newcommand{\ind}{\mathsf{IND}}
\newcommand{\indb}{\mathsf{IND}_{\beta}^{\mife}}

\newcommand{\sampleuniform}{\ensuremath{\overset{\$}{\leftarrow}}\xspace}
\newcommand{\samp}{\sampleuniform}

\newcommand{\noise}{\ensuremath{\nu}}							 

\newcommand{\distr}{\ensuremath{\mathbb{D}}\xspace} 

\newcommand{\funcFamPlain}{\ensuremath{\mathcal{F}_{n,\pi}}\xspace}
\newcommand{\funcFam}[2]{\ensuremath{\mathcal{F}_{#1}^{#2}}\xspace}
\renewcommand\funcFam{\cF_S^{m_\ell}}
\newcommand{\funcFamD}{\ensuremath{\funcFam{n,\{m, p\}}{\degree}}}

\newcommand{\sumN}{\sum_{i \in [\numCl]}}

\newcommand{\ifefull}{\ensuremath{\ife = (\isetup,\allowbreak \ienc,\allowbreak \ikeygen,\allowbreak \idec)}\xspace}
\newcommand{\ife}{\ensuremath{\mathsf{siFE}}\xspace}
\renewcommand{\ife}{\ensuremath{\mathsf{iFE}}\xspace}
\newcommand{\isetup}{\ensuremath{\mathsf{siSetup}}\xspace}
\renewcommand{\isetup}{\ensuremath{\mathsf{iSetup}}\xspace}
\newcommand{\ipp}{\ensuremath{\mathsf{si\pp}}\xspace}
\newcommand{\iek}{\ensuremath{\mathsf{si\ek}}\xspace}
\newcommand{\imsk}{\ensuremath{\mathsf{si\msk}}\xspace}
\newcommand{\impk}{\ensuremath{\mathsf{si\mpk}}\xspace}
\newcommand{\ienc}{\ensuremath{\mathsf{si\enc}}\xspace}
\renewcommand{\ienc}{\ensuremath{\mathsf{iEnc}}\xspace}
\newcommand{\ikeygen}{\ensuremath{\mathsf{si\keygen}}\xspace}
\renewcommand{\ikeygen}{\ensuremath{\mathsf{iKeyGen}}\xspace}
\newcommand{\idec}{\ensuremath{\mathsf{si\dec}}\xspace}
\renewcommand{\idec}{\ensuremath{\mathsf{iDec}}\xspace}
\newcommand{\ict}{\ensuremath{\mathsf{si\ct}}\xspace}
\newcommand{\idk}{\ensuremath{\mathsf{si\dk}}\xspace}

\newcommand{\phfe}{\ensuremath{\mathsf{phFE}}}
\newcommand{\phsetup}{\ensuremath{\mathsf{phSetup}}\xspace}

\newcommand{\phek}{\ensuremath{\mathsf{ph\ek}}\xspace}
\newcommand{\phmsk}{\ensuremath{\mathsf{ph\msk}}\xspace}
\newcommand{\phmpk}{\ensuremath{\mathsf{ph\mpk}}\xspace}
\newcommand{\phenc}{\ensuremath{\mathsf{ph\enc}}\xspace}
\newcommand{\phkeygen}{\ensuremath{\mathsf{ph\keygen}}\xspace}
\newcommand{\phdec}{\ensuremath{\mathsf{ph\dec}}\xspace}
\newcommand{\phct}{\ensuremath{\mathsf{ph\ct}}\xspace}
\newcommand{\phdk}{\ensuremath{\mathsf{ph\dk}}\xspace}

\newcommand{\als}{\ensuremath{\mathsf{ALS}}\xspace}

\newcommand{\rand}{\mathsf{rand}}

\newcommand{\game}[1]{\ensuremath{\mathsf{G}_{#1}}\xspace} 
\newcommand{\hybrid}[1]{\textbf{Hybrid \ensuremath{\H_{#1}}:}}

\definecolor{graycolor}{gray}{0.75}
\definecolor{grcolor}{gray}{0.7}
\definecolor{gcolor}{gray}{0.85}

\definecolor{color}{cmyk}{1.0, 0, 0.35, 0}
\newcommand{\markedcolor}{color}
\newcommand{\markedcolorfh}{\markedcolor}

\newcommand{\marked}[1]{{\color{\markedcolor}#1}}
\newcommand{\fhcha}[1]{{\color{\markedcolorfh}#1}}
\newcommand{\cou}[2]{\mathsf{count}_{#1}(#2)}

\renewcommand{\ppt}{\ensuremath{\mathsf{PPT}}\xspace}

\renewcommand{\cref}{\Cref}

\ifdefined\eprint
\AtEndEnvironment{proof}{\phantom{}\qed}
\fi


{\endMakeFramed}

	\definecolor{cb1}{rgb}{0.0, 0.0, 0.502}
\definecolor{cb2}{rgb}{1.0, 0.502, 0.0}
\definecolor{cb3}{rgb}{0.0, 0.502, 0.0}
\definecolor{cb4}{rgb}{0.663, 0.663, 0.663}


%% file: macros/acronyms.tex
\DeclareAcronym{dumdum}{%
  short = {shortform},
  long  = {longform},
  short-indefinite   = {an},
  short-plural       = {ending},
  short-plural-form  = {shortplural},
  long-indefinite    = {an},
  long-plural        = {ending},
  long-plural-form   = {longplural},
  pdfstring          = {string},
}

\DeclareAcronym{gdpr}{
	long = {General Data Protection Regulation},
	short = {GDPR},
	tag = {part1},
}

\DeclareAcronym{tgdynmife}{
	long = {tagged dynamic \acl{nmife}},
	short = {tgDyNMIFE}
}

\DeclareAcronym{tgdynmcfe}{
	long = {tagged dynamic \acl{nmcfe}},
	short = {tgDyNMCFE},
	tag = {part1},
}

\DeclareAcronym{pgd}{
	long = {private gradient descent},
	short  = {pGD},
	tag = {part1},
}

\DeclareAcronym{epa}{
	long = {electronic patient record},
	short = {ePA},
	tag = {part1},
}

\DeclareAcronym{smnh}{ 
	long = {single-message-and-noise-hiding},
	short  = {SMN-H},
}

\DeclareAcronym{fh}{ 
	long = {function-hiding},
	short  = {FH},
	tag = {part1},
	short-indefinite = {an},
	long-indefinite = {a},
}

\DeclareAcronym{pfh}{ 
	long = {partial function-hiding},
	short  = {PFH},
	tag = {part1},
	short-indefinite = {a},
	long-indefinite = {a},
}

\DeclareAcronym{mnh}{ 
	long = {message-and-noise-hiding},
	short  = {MN-H},
}

\DeclareAcronym{edDP}{ 
	long = {($\epsilon, \delta$)-differential privacy},
	short  = {($\epsilon, \delta$)-DP},
}

\DeclareAcronym{eDP}{ 
	long = {$\epsilon$-differential privacy},
	short  = {$\epsilon$-DP},
}

\DeclareAcronym{ppt}{ 
	long = {probabilistic polynomial time},
	short  = {PPT},
	tag = {part1},
}

\DeclareAcronym{nmife}{
	long = {noisy multi-input functional encryption},
	short  = {NMIFE},
	tag = {part1},
}

\DeclareAcronym{mife}{
	long = {multi-input functional encryption},
	short  = {MIFE},
	tag = {part1},
	short-indefinite = {an},
	long-indefinite = {a},
}

\DeclareAcronym{fe}{ 
	long = {functional encryption},
	short  = {FE},
	tag = {part1},
}

\DeclareAcronym{he}{ 
	long = {homomorphic encryption},
	short  = {HE},
	tag = {part1},
}

\DeclareAcronym{mpc}{ 
	long = {multi-party computation},
	short  = {MPC},
	tag = {part1},
}

\DeclareAcronym{keygen}{ 
	long = {key generation},
	short  = {KeyGen},
}

\DeclareAcronym{dp}{ 
	long = {differential privacy},
	short  = {DP},
	tag = {part1}
}

\DeclareAcronym{mipe}{ 
	long = {multi-input inner product functional encryption},
	short  = {MIPE},
}

\DeclareAcronym{fhipe}{ 
	long = {function-hiding multi-input inner product functional encryption},
	short  = {FH-MIPE},
}

\DeclareAcronym{dpvs}{
	long = {dual pairing vector space},
	short  = {DPVS},
}

\DeclareAcronym{ppml}{
	long = {privacy preserving machine learning},
	short  = {PPML},
	tag = {part1},
}

\DeclareAcronym{ml}{
	long = {machine learning},
	short  = {ML},
	tag = {part1},
	short-indefinite = {an},
	long-indefinite = {a},
}

\DeclareAcronym{gd}{
	long = {gradient descent},
	short  = {GD},
	tag = {part1},
}

\DeclareAcronym{fl}{
	long = {federated learning},
	short  = {FL},
}

\DeclareAcronym{quadNMIFEsmnh}{
	long = {one-time-message-and-noise-hiding},
	short  = {OT-MN-H},
}

\DeclareAcronym{quadNMIFEfh}{
	long = {function-hiding},
	short  = {FH},
}

\DeclareAcronym{prf}{
	long = {pseudo-random function},
	short  = {PRF},
	tag = {part1},
	}

\DeclareAcronym{mgfe}{
	long = {mixed-group \ac{fe}},
	short  = {mg-FE},
}

\DeclareAcronym{mgmife}{
	long = {mixed-group multi-input \acl{fe}},
	short  = {mg-MIFE},
}

\DeclareAcronym{otp}{
	long = {one-time-pad},
	short  = {OTP},
	tag = {part1},
}

\DeclareAcronym{pp}{
	long = {privacy preserving},
	short = {PP}}

\DeclareAcronym{ip}{
	long = {inner-product},
	short  = {IP},
	tag = {part1},
}

\DeclareAcronym{otmnh}{
	long = {one-time-message-and-noise-hiding},
	short  = {OT-MN-H},
}

\DeclareAcronym{ot}{
	long = {one-time},
	short  = {OT},
	tag = {part1},
}

\DeclareAcronym{quiltfh}{
	long = {function-hiding},
	short  = {FH},
}
\DeclareAcronym{nh}{
	long = {noise-hiding},
	short  = {NH},
}

\DeclareAcronym{nmcfe}{
	long = {noisy multi-client functional encryption},
	short  = {NMCFE},
}

\DeclareAcronym{mcfe}{
	long = {multi-client functional encryption},
	short  = {MCFE},
	tag = {part1},
}

\DeclareAcronym{io}{
	long = {indistinguishability obfuscation},
	short = {iO},
}

\DeclareAcronym{lwe}{
	long = {Learning with Errors},
	short = {LWE},
}

\DeclareAcronym{dcr}{
	long = {Decision Composite Residuosity},
	short  = {DCR},
	tag = {part1},
}

\DeclareAcronym{pk}{
	long = {public key},
	short = {PK},
}

\DeclareAcronym{sk}{
	long = {secret key},
	short = {SK},
}
\DeclareAcronym{ipfe}{
	long = {inner-product functional encryption},
	short = {IPFE},
}

\DeclareAcronym{nfe}{
	long = {noisy functional encryption},
	short  = {noisy FE},
}

\DeclareAcronym{lhl}{
	long = {Leftover Hash Lemma},
	short = {LHL}, 
}

\DeclareAcronym{cl}{
	long = {complexity leveraging},
	short  = {CL},
}

\DeclareAcronym{ddh}{
  short = DDH,
  long  = decisional Diffie--Hellman
}
\DeclareAcronym{klin}{
  short = \ensuremath{k}-LIN,
  long  = \ensuremath{k}-linear,
  sort  = k-LIN
}

\DeclareAcronym{ldp}{
  short = LDP,
  long  = local differential privacy
}

\DeclareAcronym{dlog}{
  short = DLog,
  long  = discrete logarithm
}

%% file: macros/higher-macro.tex
\newtheorem*{theoremrep}{Theorem \ref*{high:thm:secddhMIFE}}

\renewcommand{\hybrid}[1]{\ensuremath{\mathsf{H}_{#1}}\xspace}
\renewcommand{\funcFam}[2]{\ensuremath{\mathcal{F}_{#1}^{#2}}\xspace}

\renewcommand{\ipp}{\ensuremath{\mathsf{si\pp}}\xspace}
\renewcommand{\iek}{\ensuremath{\mathsf{si\ek}}\xspace}
\renewcommand{\imsk}{\ensuremath{\mathsf{si\msk}}\xspace}
\renewcommand{\impk}{\ensuremath{\mathsf{si\mpk}}\xspace}
\renewcommand{\ienc}{\ensuremath{\mathsf{si\enc}}\xspace}

\renewcommand{\ikeygen}{\ensuremath{\mathsf{si\keygen}}\xspace}
\renewcommand{\idec}{\ensuremath{\mathsf{si\dec}}\xspace}

\renewcommand{\pp}{\ensuremath{\mathsf{PP}}\xspace}
\renewcommand{\msk}{\ensuremath{\mathsf{MSK}}\xspace}
\renewcommand{\mpk}{\ensuremath{\mathsf{MPK}}\xspace}
\renewcommand{\pek}{\ensuremath{\mathsf{MPK}}\xspace}
\renewcommand{\ek}{\ensuremath{\mathsf{EK}}\xspace}
\renewcommand{\eki}{\ensuremath{\ek_i}\xspace}

\renewcommand{\ct}{\ensuremath{\mathsf{CT}}\xspace}

\renewcommand{\dk}{\ensuremath{\mathsf{DK}}\xspace}

%% file: paper/abstract.tex
\begin{abstract}
	Multi-input functional encryption (MIFE) enables fine-grained computation over data encrypted by multiple clients by issuing function-specific decryption keys.
	Since full-fledged MIFE requires impractical tools, even in the presence of just one client, efficient constructions from standard assumptions are known only for restricted function classes such as affine or quadratic functions.

	In this work, we present a compact MIFE scheme for polynomials of arbitrary degree by focusing on schemes restricted to one ciphertext per client, so-called one-time MIFE schemes.
	Our construction is recursive, using a one-time function-hiding MIFE scheme for degree $D-1$, in which the decryption key hides the function it encodes, to build a one-time MIFE scheme for degree $D$.
	This MIFE scheme for degree $D$ can in turn be made function-hiding using a single-input function-hiding scheme for affine functions.
	Consequently, arbitrary degrees can be obtained by iterating this construction, starting from a linear base case.
	The security of our construction relies directly on the security of its underlying building blocks, without any additional hardness assumptions.

	We present our scheme as a partially function-hiding scheme that lets each decryption key designate which coefficients stay secret and which are public, improving efficiency for sparse polynomials without affecting the fully function-hiding and non-function-hiding variants.
\end{abstract}

%% file: paper/introduction.tex
\section{Introduction}

\Ac{fe} \cite{TCC:BonSahWat11} is an advanced cryptographic primitive that overcomes the all-or-nothing limitation of traditional encryption schemes by allowing fine-grained access to encrypted data.
More specifically, \ac{fe} allows the release of decryption keys $\dk_f$ tied to specific functions $f$ such that $\dk_f$ can be used to compute $f(x)$ from an encryption of $x$ without revealing any additional information about $x$.

There has been extensive research focusing on full-fledged \ac{fe} schemes, \ie schemes supporting arbitrary functions and an arbitrary number of ciphertexts and decryption keys~\cite{FOCS:GGHRSW13,STOC:GKPVZ13,TCC:BoyChuPas14,C:Waters15,TCC:GGHZ16}.
However, these constructions require heavy tools such as indistinguishability obfuscation or multilinear maps and are thus not feasible in practice.
Therefore, other works have focused on specific function classes such as inner products \cite{PKC:ABDP15,C:AgrLibSte16,EC:AGRW17,AC:Tomida19,PKC:MKMS22,C:HYLG25} or quadratic functions \cite{C:AgrGoyTom21,TCC:AgrGoyTom22,EC:Tomida23}.
Instead of restricting the function class, a different approach focuses on bounded collusion, \ie the adversary is only allowed to obtain a limited number of decryption keys \cite{C:GorVaiWee12,TCC:anaVai19}.

Further, the notion of \ac{fe} has been extended to \ac{fh} \cite{AC:BonRagSeg13,AC:BisJaiKow15,JC:BraSeg18,SCN:KLMMRW18,AC:Tomida19}, which demands that nothing about the function $f$ is leaked from the decryption key $\dk_f$ except for the output $f(x)$,
and \ac{mife} \cite{AC:BGJS15,AC:GoyJaiONe16,EC:AGRW17,C:ACFGU18,TCC:AgrGoyTom21,C:AgrGoyTom21}, which allows the evaluation of multivariate functions over multiple encrypted inputs, \ie $f(x_1, \dots, x_{\numCl})$, where each ciphertext $\ct_{i}$ is associated with a slot $i$.
Both notions can also be combined to obtain an \ac{fh} \ac{mife} scheme \cite{PKC:DatOkaTom18}.

Although \ac{mife} cryptographically protects the inputs, revealing only the intended function output, its practical deployment requires careful consideration.
It is well known that even the intended function output may leak excessive information about the underlying plaintexts.
This issue becomes particularly relevant when decryption keys for different functions are requested iteratively~\cite{PoPETS:CFLS20,II25}.

To mitigate this statistical leakage, a common approach is to add a layer of privacy protection, \eg through \ac{dp} \cite{dwork2025differential}.
\Ac{dp} is a widely used approach for providing output privacy guarantees when analyzing sensitive data.
Its core idea is that, from the output of a computation, an analyst should not be able to determine whether any particular individual's data was included in the dataset.
Classical \ac{dp} is primarily designed for static databases, where the randomized mechanism is applied once to a fixed dataset.
Reusing the same randomness across multiple dataset versions may allow an adversary to cancel the noise and invalidate the intended privacy guarantees.

A standard way of achieving \ac{dp} is to perturb the function output by adding carefully calibrated random noise, \ie computing $f(x)+\noise$.
The distribution of $\noise$ depends on the sensitivity of the function, while the sampled noise itself must remain secret.

Consequently, when combining \ac{mife} with \ac{dp}  to achieve both input and output privacy, the noise  has to be embedded into the decryption key $\dk_f$ without being revealed to the decryptor.
Furthermore, each sampled noise value may only be used for a single dataset instance, naturally restricting each ciphertext slot to a single encryption and resulting in a static dataset.

These observations motivated a new line of work on \ac{ot} (MI)\ac{fe} schemes, which allow only one ciphertext per client while supporting multiple decryption keys~\cite{PoPETS:ECLP24,PETS:ZASH24,alborch2026simulation}.
To combine such schemes with \ac{dp}, the notion of \ac{nmife} was introduced in~\cite{PETS:ZASH24}.
Instead of hiding the entire function, \ac{nmife} only conceals its additive constant, into which the sampled \ac{dp} noise can be incorporated, providing a weaker but sufficient notion compared to fully  \ac{fh} \ac{mife}.

While the \ac{ot} ciphertext restriction is primarily motivated by the integration of \ac{dp}, it also opens the door to significantly more efficient \ac{mife} constructions.
However, existing schemes are still limited to the evaluation of affine or quadratic functions~\cite{ACSAC:SHZ25,zalonis2026new}.

This may already be sufficient in some use cases, \eg when all higher-degree monomials can be precomputed by the clients.
A simple example is the cubic function $f(x_1, x_2) = 3x_1^2\cdot x_2$, assuming that $x_1$ and $x_2$ belong to the same client.
Then the client can precompute and encrypt all monomials up to the supported degree, \ie it encrypts the vector $\tilde{x} = (x_1^3, x_1^2x_2, x_1x_2^2, x_2^3, x_1^2, x_1x_2, x_2^2, x_1, x_2)$.
The decryption key then simply encodes the function $\tilde{f}(\tilde{x}) = 3\tilde{x}[2]$, where $\tilde{x}[2]$ denotes the second element of $\tilde{x}$.
This approach is feasible for all such decomposable functions, even in the multi-input setting, \eg for machine learning training on horizontally distributed data~\cite{ACSAC:SHZ25}.

However, precomputing monomials causes the ciphertext size to grow exponentially with the polynomial degree.
Further, this approach is  infeasible for vertically distributed data, where the data is split across multiple parties.
This includes use cases such as non-separable datasets of medical records, in which each hospital holds different attributes of the same patient,  or consumer credit profiles, in which a bank holds account balances, an employer holds income and tenure, and a utility holds payment history, all for the same individual.
Consequently, the approach of precomputing monomials cannot capture interaction terms involving several parties, compute higher-order statistics such as skewness or kurtosis, or evaluate higher-degree polynomials.
Such polynomials frequently arise in machine learning applications, for instance in the training of complex models such as neural networks with multiple layers.

Even though no \ac{mife} schemes for unbounded collusion from standard assumptions are known for function classes more expressive than quadratic polynomials, a natural question is whether restricting the number of ciphertexts per slot enables more expressive \ac{ot} \ac{mife} schemes, similar to bounding the number of decryption keys in bounded-collusion \ac{fe} schemes.
Thus, we focus on the following question:

\begin{center}
    \textit{Can we design \ac{ot} \ac{mife} schemes for more expressive function classes?}\newline
\end{center}

\subsection{Our Contribution}
We answer the above question in the affirmative by presenting a compact \ac{ot} \ac{mife} scheme for polynomial functions of degree $\degree \geq 2$, which is semi-adaptively secure.
The sizes of the ciphertexts, encryption keys, and master secret key grow linearly in $\degree$, and only the size of the decryption key grows exponentially in $\degree$, which is unavoidable as the number of monomials, and thus the number of coefficients, increases exponentially in $\degree$ as well.

The construction itself is generic and only requires an affine \ac{ot} \ac{fh} \ac{mife} scheme and a single-input \ac{ot} \ac{fh} \ac{fe} scheme as concrete instantiations.
An \ac{ot} \ac{fh} \ac{mife} scheme for degree $\degree$ is constructed recursively from instantiations for lower-degree polynomials, terminating at the affine base scheme.
The security of our construction is directly inherited from these underlying schemes, as the security proof relies on no additional hardness assumptions.

We further provide a more efficient construction of an affine \ac{fh} \ac{mife} scheme tailored to our \ac{ot} setting {based on the \ac{ddh} assumption}.
This affine \ac{ot} \ac{fh} \ac{mife} scheme can be of independent interest, for example to improve the performance of \cite{zalonis2026new}.
\cref{high:tab:sizes} summarizes the sizes of the components of our generic construction (\cref{high:sec:pfh-scheme}), our affine \ac{ot} \ac{fh} \ac{mife} scheme (\cref{high:sec:ddh-als}) and a concrete instantiation (\cref{high:sec:experiments}) that uses the latter as its affine base scheme.

We present our scheme as a \ac{pfh} \ac{mife} scheme, which partitions the coefficients of the polynomial into two sets, $\priv$ and $\pub$.
The exact values of the coefficients in $\priv$ remain hidden, while the coefficients in $\pub$ may be publicly known and revealed to the decryptor.
If $\priv = \emptyset$, the scheme reduces to a standard \ac{mife} scheme, while if $\pub = \emptyset$, it provides full \ac{fh} properties.
This framework also captures the notion of \ac{nmife} by setting all coefficients to public except for the constant noise term.

Beyond providing greater flexibility in the choice of queried functions, \ac{pfh} can improve the efficiency of the scheme for sparse polynomials whose zero coefficients are known in advance.
This setting arises, for example, in distributed estimators such as covariance estimation or interaction-effect estimation, where a small, fixed set of public terms is summed over all clients.
It also arises when training machine learning models on vertically partitioned data, where selected feature interactions correspond to cross-client terms whose support is fixed by the model architecture.

\begin{table*}[t]
    \centering
    \renewcommand{\arraystretch}{1.3}
    \caption{Component sizes for the general, affine and concrete constructions, for $\numCl$ clients, $\attr$ attributes and polynomial degree $\degree$. Here, $\phfe$ is a \ac{pfh} \ac{mife} scheme for degree $\degree-1$, $\ife$ is a single-input \ac{fh} \ac{fe} scheme for affine functions, and $\group$ is their cyclic group. \ac{fh} overhead is \marked{highlighted}.}
    \label{high:tab:sizes}
    \newcommand{\topcell}[1]{\begin{tabular}[t]{@{}c@{}}#1\end{tabular}}%
    \small
    \setlength{\tabcolsep}{3pt}
    \begin{adjustbox}{max width=\linewidth}
    \begin{tabular}{@{}lcccc@{}}
        \toprule
        Scheme & $|\ct_i|$ & $|\eki|$ & $|\msk|$ & $|\dk|$ \\
        \midrule
        General
         & \topcell{$\attr \log p + |\phct_i|$\\ \marked{$+\,m |\ict_i|$}}
         & \topcell{$\attr \log p + |\phek_i|$\\ \marked{$+\,m |\iek|$}}
         & \topcell{$\numCl \attr \log p + |\phmsk|$\\ \marked{$+\,\numCl m |\imsk|$}}
         & \topcell{$|\phdk| + \binom{\numCl m + \degree-1}{\degree} \log p$\\ \marked{$+\,\binom{\numCl m + \degree-1}{\degree} |\idk|$}} \\
        \addlinespace
        Affine
         & $(m + 3) \log p$
         & $(3m+2) \log p$
         & $\numCl (3\attr +2) \log p$
         & $(\numCl (m+1) + 2) |\group|$ \\
        \addlinespace
        Concrete
         & \topcell{$((5(\degree-2) + 2)m + 3)\log p$\\ \marked{$+4\attr \log p$}}
         & \topcell{$((6(\degree-2) + 4 )m + 2)\log p$\\ \marked{$+5\attr \log p$}}
         & $\numCl |\ek_i|$
         & \topcell{$(\numCl(m+1) + 2) |\group|$\\ $+ \left(\sum_{d=2}^{\degree-1 \marked{{}+1}} \binom{\numCl m + d-1}{d}\right) |\group|$\\ $+ \sum_{d=2}^{\degree} \binom{\numCl m + d-1}{d} \log p$} \\
        \bottomrule
    \end{tabular}
    \end{adjustbox}
\end{table*}

\subsection{Related Work}

Restricting \ac{mife} schemes to only one ciphertext per client has been shown to lead to more efficient schemes \cite{PETS:ZASH24,ACSAC:SHZ25,ACNS:ZalSchArm25}.
However, these constructions only support affine or quadratic functions.
Recently, Zalonis et al. \cite{zalonis2026new} proposed a generic construction for \ac{ot} quadratic functions using \ac{nmife} as a building block.
To relax the \ac{ot} restriction, they tag ciphertexts and decryption keys, allowing multiple tags but only one ciphertext per client per tag, such that only ciphertexts and decryption keys associated with the same tag can be successfully combined.
Note that this is also possible for our construction if we replace the truly random values with outputs of a \ac{prf} that takes the tag as an input.
They further claim that their construction can be extended to polynomials of higher degree, but give no concrete security proof.
    {Their construction decomposes a degree $\degree$ polynomial into a sum of products of an input coordinate and a polynomial of degree $\degree-1$, \eg $3x_1^2\cdot x_2 = x_2\cdot(3x_1^2)$.
        They mask the coordinate with a random element ($x_2 + r$) and evaluate the degree $(\degree-1)$ factor with an \ac{nmife} scheme whose output is also masked ($(3x_1^2) + r'$).
        Multiplying both masked factors yields the desired product plus additional terms, \eg $r\cdot 3x_1^2$, which an  \ac{fh} clean-up \ac{mife} scheme for degree $(\degree-1)$ polynomials removes.
        As their intermediate \ac{nmife} scheme needs to allow decryption over $\Z_p$, \ie support an unbounded output, it cannot be instantiated with a \ac{ddh}-based \ac{fe} scheme.
        Efficient unbounded \ac{nmife} schemes are known only for degree 1, yielding a bounded degree 2 \ac{nmife} scheme following their approach.
        However, extending their approach to degree 3 requires a degree 2 \ac{nmife} scheme over $\Z_p$, which their construction could build given a degree 1 \ac{fh} clean-up scheme over $\Z_p$.
        Although such a scheme has since been constructed \cite{shz26}, it is too costly, and finding a more efficient one and realizing an efficient degree 2 \ac{fh} clean-up scheme remain open questions.
        Thus, their higher-degree extension remains theoretical, while our decomposition supports higher degrees by avoiding intermediate \ac{nmife} calls.
    }


The authors of \cite{cryptoeprint:2024/1859} propose an interesting approach for constructing a ciphertext-bounded \ac{fe} scheme that supports a predefined number of ciphertexts ($\geq1$) and arbitrary polynomials.
Their construction exploits the fact that every polynomial can be decomposed into a sequence of quadratic functions.
While the scheme initially supports only quadratic polynomials, the encryption algorithm itself is linear with respect to the message.
This allows the encryption algorithm to be composed with arbitrary quadratic functions, enabling repeated compositions of quadratic polynomials and, consequently, the evaluation of arbitrary polynomials.
However, the scheme does not support multi-input functionalities.
Furthermore, although the authors use their construction to realize a fully encrypted machine learning inference protocol, they achieve evaluation only for a two-layer neural network, and even in this setting the inference requires several hours.

\subsection{Outline}
The paper is structured as follows.
\Cref{high:sec:to} provides an overview of our construction.
\Cref{high:sec:prelims} gives the necessary background to understand our \ac{ot} \ac{pfh} \ac{mife} scheme in \cref{high:sec:pfh-scheme}, whose security is proven in \cref{high:sec:ph-security}.
\Cref{high:sec:ddh-als} presents an affine \ac{ot} \ac{fh} \ac{mife} based on the \ac{ddh} assumption, which serves as the base scheme for our higher-degree construction.
Experimental results are discussed in \cref{high:sec:experiments}.

%% file: paper/to.tex
\section{Technical Overview}\label{high:sec:to}
Let us describe the high-level idea behind our construction.
For this overview, we assume each of the $\numCl$ clients is in possession of a single input $x_i \in \Z_p$ and all computations are performed over the finite field $\Z_p$, unless stated otherwise.

To simplify expressions, let us focus on polynomials of a fixed degree $\degree$, \ie
\begin{align}\label{high:eq:fctD}
    f(x_1, \dots, x_{\numCl}) = \sum_{I \in [\numCl]^{\degree}} \coeff_I \prod_{j \in [\degree]} x_{I[j]},
\end{align}
where each monomial has degree exactly $\degree$.
That is, for now we do not consider monomials of degree $ < \degree$.
Let $I \in [\numCl]^{\degree} = \{1, \dots, \numCl\}^{\degree} $ be a sequence of numbers, where $I[j]$ references one of the plaintexts used for this monomial.
This means that, in the case of $\degree = 2$, all monomials are of the form $\coeff_{(i,k)}x_i x_k$, with $I = (i,k) \in [\numCl]\times [\numCl]$.

First, let us describe the main idea for achieving \ac{ot} schemes for higher degrees, starting without the \ac{fh} property.

\paragraph{Construction Method.}
The main challenge for (MI)\ac{fe} schemes for polynomials is to compute the monomial $\coeff_I \prod_{j \in [\degree]} x_{I[j]}$ from the ciphertexts provided by potentially multiple clients.
In contrast, summing the resulting monomials is typically easier, as additive secret-sharing techniques can be used.
We therefore first focus on constructing each individual monomial.

Since we operate in the \ac{ot} setting, each client is allowed to produce exactly one ciphertext encoding $x_i$.
This enables us to build the ciphertexts as \ac{otp} encryptions $\ct_i = x_i + \mask_i \mod p$, where $\mask_i \samp \Z_p$ is a random mask.

To generate one monomial of the function for $I \in [\numCl]^{\degree}$, one can compute
\begin{align}\label{high:eq:monomial}
    \coeff_I\prod_{j \in [\degree]} \ct_{I[j]} = \coeff_I\prod_{j \in [\degree]} x_{I[j]} + \rand_I,
\end{align}
where $\rand_I$ is randomness dependent on the ciphertexts and coefficient.

For example, in the case of $\degree = 2$, multiplying two ciphertexts $\ct_i, \ct_k$ with the corresponding coefficient $c_{(i,k)}$ gives us
$c_{(i,k)} x_i x_k + \rand_{(i,k)} $ with
$\rand_{(i,k)} = \coeff_{(i,k)}(x_i \mask_k + x_k \mask_i + \mask_i \mask_k)$ for each $i,k \in [\numCl]$.
Thus, $\rand_{(i,k)}$ can be identified with a polynomial of degree 1 in the plaintexts.

Extending the example to degree $\degree$, we see that $\rand_I$ can in general implicitly be identified with a polynomial of degree at most $\degree - 1$ in the plaintexts, where the coefficients are dependent on the masks $\mask_i$ and the coefficient $\coeff_I$.
Hence, we can make use of an (\ac{ot}) \ac{fh} \ac{mife} scheme for polynomials of degree $\degree - 1$ to remove the randomness.
The \ac{fh} property guarantees that the masks are not leaked.
However, as currently only \ac{fh} \ac{mife} schemes for affine functions exist, this would only yield a quadratic scheme.

\paragraph{Function-Hiding for Degree $\degree$.}
To overcome this limitation, we propose an approach to extend our construction to support \ac{ot} \ac{fh} \ac{mife} schemes of degree $\degree \geq 2$, which we present next at a high level.


Let $\fe = (\setup, \enc, \keygen, \dec)$ be an \ac{mife} scheme constructed as above.
To transform $\fe$ into an \ac{fh} scheme, we have to mask the coefficients of $f$.
This can again be done by sampling random values $\maskf_I \samp \Z_p$ for all $I \in [\numCl]^{\degree}$ and defining $\widetilde{\coeff}_I = \coeff_I + \maskf_I$.
Then, \cref{high:eq:monomial} transforms to
\begin{align}\label{high:eq:monomial-fh}
    \widetilde\coeff_I\prod_{j \in [\degree]} \ct_{I[j]} = \coeff_I\prod_{j \in [\degree]} x_{I[j]} + \widetilde\rand_I.
\end{align}
However, $\widetilde\rand_I$ can no longer be seen as a polynomial of degree at most $\degree - 1$ in the plaintexts, but only as a polynomial of degree $\degree$ as it contains the term $\maskf_I \prod_{j \in [\degree]} x_{I[j]}$.
In our example of $\degree = 2$, the multiplication with the masked coefficient $\widetilde\coeff_{(i,k)}$ and the corresponding ciphertexts would yield
$\widetilde\rand_{(i,k)} = \coeff_{(i,k)}(x_i \mask_k + x_k \mask_i + \mask_i \mask_k) + \maskf_{(i,k)}(x_i x_k + \mask_i \mask_k)$, where the latter part contains a monomial of degree $2$ in the plaintexts.

We solve this problem by splitting the computation of the monomial into multiple steps to reduce the degree of the polynomial representing $\widetilde\rand_I$.
First, we compute
\begin{align}\label{high:eq:monomial-first-monomial}
    \widetilde\coeff_I\ct_{I[1]} = \coeff_I x_{I[1]} + \maskf_I x_{I[1]}+ \rand',
\end{align} where $\rand'$ only depends on the coefficient $\coeff_I$ and the masking values $\mask_{I[1]}$ and $\maskf_I$.
Thus, we can ignore $\rand'$ for now, as it can be removed by the final clean-up \ac{fh} scheme of degree $\degree-1$, since all these values are known during the decryption key generation.

This still leaves the term $\maskf_I x_{I[1]}$ masking our desired first term, which we must eliminate to avoid an increase in degree when combining all required ciphertexts.
We achieve this by introducing an additional single-input \ac{fh} scheme, dubbed $\ife$, that supports affine functions, \ie functions of the form $f(x) = a x + b$.
For each plaintext $x_i$, an additional $\ife$ ciphertext is generated, so that during decryption the term  $\maskf_I x_{I[1]}$ can be removed from \cref{high:eq:monomial-first-monomial}.
Combining the result with the other ciphertexts contained in the monomial yields
\begin{align}\label{high:eq:monomial-perturbed-down}
    (\coeff_I x_{I[1]} + \rand'')\prod_{j \in [2, \degree]} \ct_{I[j]} = \coeff_I\prod_{j \in [\degree]} x_{I[j]} + \widetilde\rand_I',
\end{align}
where $\widetilde\rand_I'$ is now again a polynomial of degree at most $\degree - 1$ in the plaintexts and can be removed by the clean-up \ac{fh} scheme of degree $\degree - 1$.


\paragraph{Partially Function-Hiding.}
Both the non-\ac{fh} and the \ac{fh} variant can be viewed as instances of a more general construction that allows one to specify flexibly, for each decryption-key query, which coefficients are public and which are private.
We refer to such a scheme as \ac{pfh} since only a subset of the function's coefficients is concealed.
Allowing the clean-up \ac{fh} scheme to be \ac{pfh} yields particularly efficient constructions, as further discussed below.



\paragraph{Building Blocks.}
Our construction requires a concrete instantiation of an affine \ac{fh} \ac{mife} scheme and a single-input \ac{fh} \ac{fe} scheme as building blocks to recursively increase the degree.
Both such schemes already exist \cite{PKC:DatOkaTom18}. However, their allowance for multiple ciphertexts per client is an unnecessary feature for us that only hurts efficiency.

In \cref{high:sec:ddh-als}, we provide a more efficient construction of an \ac{fh} \ac{mife} scheme, which can also be used as the single-input scheme, tailored to our \ac{ot} setting.
This scheme does not rely on bilinear pairings but relies directly on the hardness of the \ac{ddh} problem in a cyclic group $\group$ of prime order $p$.

However, \cref{high:eq:monomial-first-monomial} gives us a random value in $\Z_p$, which we need to combine with the decryption result of $\ife$ to remove the term $\maskf_I x_{I[1]}$.
This term should be masked by another random pad to mitigate possible leakage.
Thus, in our case, $\ife$ outputs a perturbed $\maskf_I x_{I[1]}$, which is also a random element in $\group$.
This value cannot be directly subtracted in its $\Z_p$ representation, since computing the discrete logarithm is hard.

Instead, we can lift $\widetilde\coeff_I\ct_{I[1]}$ (\cref{high:eq:monomial-first-monomial}) to $\group$ and perform the subtraction there.
Since all other ciphertexts are represented in $\Z_p$, they can be multiplied by the group representation of $\coeff_I x_{I[1]} + \rand''$, yielding \cref{high:eq:monomial-perturbed-down}.
It remains only to ensure that our clean-up \ac{fh} scheme operates over the same group $\group$ as $\ife$, which can be achieved straightforwardly.


\begin{remark}
    Our construction relies only on the security of its concrete building blocks and not on any additional hardness assumption.
    Hence, any \ac{ot} \ac{fh} \ac{mife} scheme for degree-$1$ polynomials and any \ac{ot} single-input \ac{fh} scheme for affine functions based on other assumptions can be plugged in to base our construction on those assumptions.

    Neglecting efficiency, the affine \ac{ot} \ac{fh} \ac{mife} scheme of \cite{shz26} yields a scheme under \ac{lwe}, and applying their idea to the scheme of \cite{C:AgrLibSte16} under \ac{dcr} with correctness over $\Z_N$ gives a scheme under yet another assumption.

    {Although our instantiation is efficient enough to go beyond degree $2$, its efficiency is limited by the discrete logarithm recovery in $\group$, which restricts the polynomial output range (see \cref{high:rem:poly-bound}), and by the cost of operations in $\group$.
        A more efficient affine \ac{ot} \ac{fh} \ac{mife} scheme would thus directly yield a more practical scheme for higher degrees via our construction.}
\end{remark}

%% file: paper/preliminaries.tex
\section{Preliminaries}\label{high:sec:prelims}

\subsection{Notation}

An overview of commonly used notation can be found in \cref{high:tab:notation}.
For $I=(i,j)$, we sometimes write $\x_I$ instead of $\x_{I[1]}[I[2]] = \x_i[j]$ in \cref{high:sec:pfh-scheme} and \cref{high:sec:ph-security} for better readability.

\begin{table}
	\caption{Notation}
	\label{high:tab:notation}

	\renewcommand{\arraystretch}{1.2}

	\begin{tabular}{@{}l p{0.75\columnwidth}@{}}
		\toprule
		$\secparam$                  &
		Security parameter                                                                                                                                                                                                                                            \\

		$\Z_p$                       &
		Residue class ring of size $p$                                                                                                                                                                                                                                \\

		$x \sampleuniform \Z_p$      &
		Uniform sampling of an element $x$ from $\Z_p$                                                                                                                                                                                                                \\

		$[n]$                        &
		$\{1, \dots, n\}$ for $n \in \N$                                                                                                                                                                                                                              \\

		$[n_1,n_2]$                  &
		$\{n_1, \dots, n_2\}$ for $n_1 \leq n_2 \in \N$                                                                                                                                                                                                               \\

		$\vec{x}$                    &
		Vector                                                                                                                                                                                                                                                        \\

		$\vec{x}[j]$                 &
		$j^{\text{th}}$ element of a vector $\vec{x}$                                                                                                                                                                                                                 \\

		$(\vec x, \vec y)$           &
		Concatenation of vectors $\vec x$ and $\vec y$ of lengths $n$ and $m$, \ie $(\vec x[1], \dots,
			                                                                          \vec x[n], \vec y[1], \dots, \vec y[m])$                                                                                                                                           \\

		$\gspace{x}{\fe}$            &
		Representation of $x$ in the group in which the \ac{fe} scheme $\fe$ operates                                                                                                                                                                                   \\

		$\ordernm{d}$                & Ordered set of length $d$ of tuples of indices, defined as
		\(\begin{aligned}[t]
			  \{ & ((i_1,j_1),\ldots,(i_d,j_d)) \in ([n]\times[m])^{d} \mid \\
			     & (i_k,j_k)\leq(i_{k+1},j_{k+1})
			  \quad \forall k\in[d-1]\}
		  \end{aligned}\)
		\\

		$\indexi$                    &
		Element in $\ordernm{d}$, \ie a multi-index vector                                                                                                                                                                                                              \\

		$\veci$                      &
		Element in multi-index vector, \ie $\veci = (i_k, j_k) \in \indexi$                                                                                                                                                                                           \\

		$\indexi + \indexj$          &
		Joint ordered vector of two multi-index vectors, \ie $\indexi + \indexj := \mathsf{sort}(\veci_1, \ldots, \veci_d, \vecj_1, \ldots, \vecj_k),$ where $\mathsf{sort}$ sorts the elements in non-decreasing order according to the lexicographic order of $\nm$ \\

		$\cou{\veci}{\indexi}$       &
		Counts the number of occurrences of $\veci$ in $\indexi$                                                                                                                                                                                                      \\

		\acs{ppt}                    &
		\Acl{ppt}                                                                                                                                                                                                                                                     \\

		$\negl: \N \rightarrow \R^+$ &
		Negligible function, \ie for every $c \in \N$, there exists a $\tau \in \N$ such that for all $x \in \N$ with $x > \tau$, it holds that  $\negl(x)< 1/x^c$                                                                                                    \\

		\bottomrule
	\end{tabular}

\end{table}

\subsection{Multi-Input Functional Encryption}
Next, let us recall the standard definition of an \ac{mife} scheme.
\begin{definition}[Multi-Input Functional Encryption]
	Let $\cF = \{\funcFamPlain\}_{\numCl \in \N}$ be an ensemble where each $\funcFamPlain$ is a family of $\numCl$-ary functions, \ie $f\in \funcFamPlain$ is defined as $f: \cX_1 \times \dots \times \cX_{\numCl} \to \cY$ and $\pi$ is an additional set of parameters.
	A \acl{mife} scheme for~$\cF$ is a tuple of algorithms~$\mife=(\setup, \enc, \keygen, \dec)$ defined as follows:
	\begin{description}
		\item[$\setup(1^\sep, \funcFamPlain) \to (\msk, \{\eki\}_{i \in [\numCl]}, \pp)$:] Takes as input a security parameter $\sep$ and a description of $\funcFamPlain\in \cF$. It outputs a master secret key~$\msk$, encryption keys $\{\eki\}_{i \in [\numCl]}$ and the public parameters $\pp$, which are implicitly taken by all other algorithms.
		\item[$\enc(\eki, i, x_i) \to \ct_i$:] Takes as input the encryption key~$\eki$ for slot $i \in [\numCl]$ and a message $x_i \in \cX_i$. It outputs a ciphertext~$\ct_i$.
		\item[$\keygen(\msk, f) \to \dk_f$:] Takes as input the master secret key~$\msk$, a function $f \in \funcFamPlain$ and outputs a decryption key~$\dk_{f}$.
		\item[$\dec(\dk_{f}, \ct_1, \dots, \ct_{\numCl}) \to y$:] Takes as input a decryption key~$\dk_{f}$ and $\numCl$ ciphertexts. It outputs a value $y \in \cY$.
	\end{description}

	A scheme \mife as defined above is called \emph{correct} if for all $\numCl\in \N$, $f \in \funcFamPlain$ and all  $x_i \in \cX_i$, $i\in[\numCl]$, it holds that
	\begin{align*}
		\Pr \left(\dec(\dk_{f}, \ct_1, \dots, \ct_{\numCl}) = f(x_1, \dots, x_{\numCl})\right)
		\geq 1-\negl(\sep),
	\end{align*}
	where $(\msk, \{\eki\}_{i \in [\numCl]}, \pp) \gets \setup(1^\sep, \funcFamPlain),$ $\ct_i \gets \enc(\eki, \allowbreak i,\allowbreak  x_i)$ for all $i\in[\numCl],$ $ \dk_f \gets \keygen(\msk, f)$ and the probability is taken over the coins of $\setup$, $\enc$ and $\keygen$.
\end{definition}

Let us define the security notion of \ac{pfh} \ac{mife}, which is a generalization of the security notions of regular and \ac{fh} \ac{mife}.
Intuitively, security guarantees that the ciphertexts and decryption keys reveal nothing about the encrypted messages or the private parts of the functions beyond what the function outputs and the public function parts already disclose.

\begin{algorithm}[ht]
\centering
\begin{minipage}{0.54\linewidth}
\begin{oraclebox}
\oraclehead{$\pfh\text{-}\indb(\lambda, \numCl,  \adv)$}
	\ensuremath{(\msk, \{\ek_i\}_{i \in [\numCl]}, \pp) \gets \setup(1^\sep, \funcFamPlain)}\;
	\ensuremath{\MS= \{(x_{i}^{0}, x_{i}^{1},i)\}_{i \in [\numCl]} \gets \adv(1^\sep, \funcFamPlain)}\;
	\ensuremath{\ct_{i} \gets \enc(\ek_i, i, x_{i}^{\beta}) \quad \forall i \in [\numCl]}\;
	\ensuremath{\alpha \gets \adv^{\oracle.\keygen(\cdot, \cdot)}(\pp, \{\ct_i\}_{i \in [\numCl]})}\;
	\ensuremath{\textbf{if } \adm(\cA)=0 \textbf{ then}}\;
	\ensuremath{\quad \KwRet\ \alpha}\;
	\ensuremath{\KwRet\ \alpha \samp \{0,1\}}\;
\end{oraclebox}
\end{minipage}
\caption{Security game  $\pfh\text{-}\indb(\lambda, \numCl,  \adv)$.}\label{higher:fig:sec-exp}
\end{algorithm}

\begin{definition}[Security of \acl{ot} \acl{mife}]\label{high:def:security-nmife}
	Let \mife be a \acl{mife} scheme for the function family $\funcFamPlain$, where each function $f \in \funcFamPlain$ can be identified as $f = (f_{\pub}, f_{\priv})$.
	For $\beta \in \{0,1\}$,  we define the experiment $\pfh\text{-}\indb$, as in \cref{higher:fig:sec-exp},
	where  $\oracle.\keygen$ is an oracle that  on input $(f^0, f^1)$  outputs $\keygen(\msk, f^\beta)$ and $\oracle.\enc$ an oracle returning $\enc(\ek_i, i,  x_i^\beta)$ on input $(x_i^0, x_i^1, i)$.
	The adversary \adv is admissible, denoted by $\adm(\adv) =0$, if the following conditions hold.
	Otherwise, we say that \adv is not admissible and write $\adm(\adv) =1$.

	\begin{itemize}

		\item For all $(x_i^0, x_i^1, i) \in \MS$, for any query $(f^0, f^1)$ to $\oracle.\keygen$, we require that
		      \begin{align}\label{higher:eq:admissibility}
			      f^{0}(x_{1}^0, \dots, x_{\numCl}^0)= f^{1}(x_{1}^1, \dots, x_{\numCl}^1),
		      \end{align}
		      \ie \adv cannot distinguish the two games through the evaluation of the function.
		      %

		      %
		\item For $f = (f_{\pub}, f_{\priv})$, we require that for any query $(f^0, f^1)$ to $\oracle.\keygen$, it holds that
		      \begin{align}\label{higher:eq:public-coeff}
			      f_{\pub}^0 = f_{\pub}^1,
		      \end{align}
		      \ie the public part of the function must be identical.
	\end{itemize}

	The advantage of an adversary $\adv$ is defined as
	\begin{align*}
		\advantage_{\mife, \adv}^{\pfh\text{-}\ind}(\lambda, \numCl)
		  = |\Pr[\pfh\text{-}\ind_0^{\mife}(\lambda, \numCl,  \adv) =1]  
		  - \Pr[\pfh\text{-}\ind_1^{\mife}(\lambda, \numCl,  \adv) =1]|.
	\end{align*}

	We say that $\mife$ is semi-adaptive $\ot$-$\pfh\text{-}\ind$-secure if for any number of clients $\numCl$ and any \ppt adversary $\adv$ it holds that
	$$\advantage_{\mife, \adv}^{\pfh\text{-}\ind}(\lambda, \numCl) \leq \negl(\lambda).$$
\end{definition}

Dividing the function into a public and a private part naturally captures other common security notions.
This includes regular \ac{mife}, where $f = (f_{\pub}, \bot)$, \ac{nmife}, where $f = (f_{\pub}, c_0)$ for the constant $c_0$ and \ac{fh} \ac{mife} with $f=(\bot, f_{\priv})$.
For a fully \ac{fh} scheme, we write $\fh\text{-}\ind$ to highlight this security feature.

\paragraph{Function Families.}
In this work, we focus on the function family $\funcFamD$, which consists of all polynomials of degree at most $\degree$ over $\numCl$ vectors of length $\attr$, \ie each $f \in \funcFamD$ is defined as $f: (\Z_p^{\attr})^{\numCl} \to \Z_p$ and can be uniquely written as
\begin{align*}
	f(\xb_1, \ldots, \xb_\numCl) =\sum_{\substack{d \in [\degree]\\\indexi \in \ordernm{d}}} \coeff_{\indexi} \prod_{I \in \indexi} \xb_{I} + c_{0} \mod p,
\end{align*}
where $\coeff_{\indexi} \in \Z_p$ for all $\indexi \in \ordernm{\degree}$ and $c_0 \in \Z_p$.

Such functions can be identified through their coefficients, which can be divided into a public and a private part.
In general, we write $f = (\{c_{\indexi}\}_{\indexi \in \ordernm{d} \cup \{0\}, d \in [\degree]}, \priv, \pub)$, where $\priv$ and $\pub$ are the sets of indices of the private and public coefficients, respectively.
If $\priv$ and $\pub$ are known from the context, we omit them.

In the experiment $\pfh\text{-}\indb$, combining \cref{higher:eq:admissibility} and \cref{higher:eq:public-coeff} yields an admissible adversary if and only if
\begin{align*}
	\sum_{\indexi \in \priv}  \coeff_{\indexi}^0 \prod_{I \in \indexi} \xb_{I}^0 +\sum_{\indexi \in \pub}  \coeff_{\indexi}^0 \prod_{I \in \indexi} \xb_{I}^0 
	= \sum_{\indexi \in \priv}  \coeff_{\indexi}^1 \prod_{I \in \indexi} \xb_{I}^1 +\sum_{\indexi \in \pub}  \coeff_{\indexi}^0 \prod_{I \in \indexi} \xb_{I}^1,
\end{align*}
where $\x_0 \coloneqq 1$ to include the constant value.

\begin{remark}\label{high:rem:poly-bound}
	Although our scheme does not directly rely on the hardness of the discrete logarithm problem, one of our concrete building blocks requires computing a discrete logarithm.
In this case, $f$ has to be restricted to outputs in $[-B, B]$ for some bound $B$, so that the discrete logarithm can be found in polynomial time.
Bounding the inputs 
$|\xb_i[j]| \leq B_x$ and coefficients $|\coeff_{\indexi}| \leq B_{\coeff}$ yields 
$$|f(x)| \leq B := B_{\coeff} \sum_{d=0}^{\degree} \binom{\numCl \attr+d-1}{d} B_x^{d}.$$
If we additionally add \ac{dp} noise, we obtain $B + \Delta$ as our bound, where $[-\Delta, \Delta]$ is the range of the \ac{dp} mechanism.
Although this bound is sufficient to ensure decryption when choosing $B_x$ and $B_{\coeff}$ appropriately, it is not strictly necessary, as the output range might be known in some application, \eg privacy-preserving machine learning.

{This bound can also be used to ensure correctness in $\Z$ instead of $\Z_p$ by choosing $p > 2(B + \Delta)$.
In our concrete instantiation, this is trivially given through the polynomial bound on the discrete logarithm.}
\end{remark}

%% file: paper/pfh-ot-mife.tex
\section{Partially Function-Hiding Scheme} \label{high:sec:pfh-scheme}
In the following, we describe our \ac{ot} \ac{pfh} \ac{mife} scheme outlined in \cref{high:sec:to} in detail. 
The construction makes use of the following two building blocks:
\begin{itemize}
    \item An \ac{ot} \ac{pfh} \ac{mife} scheme for polynomials of degree $D-1$, denoted by $\phfe$. 
    \item A single-input \ac{ot} \ac{fh} \ac{fe} scheme for affine functions, denoted by $\ife$.
\end{itemize}

Note that each \ac{fh} \ac{mife} scheme directly yields a \ac{pfh} scheme for the same functionality without affecting the security or the correctness of the construction. 
That is, in our construction $\phfe$ can be replaced by an \ac{fh} scheme for polynomials of degree $D-1$.
In particular, as the recursive base scheme, we can make use of an \ac{ot} \ac{fh} \ac{mife} scheme for affine multivariate functions, \eg the scheme described in \cref{high:sec:ddh-als}.

Moreover, while our construction allows the flexibility to determine the sets of public and private coefficients per decryption key query, they can also be fixed during setup.
That is, if we set $\priv = \emptyset$, then we can omit all elements containing $\ife$, yielding a more efficient scheme. 
To clarify this in our construction, we highlight these building blocks in \fhcha{\markedcolorfh}.

To present our construction, we introduce the set  $\sortpriv{\indexi}{d}$, which is formally defined as
\begin{equation}\label{high:eq:sort-priv}
    \begin{aligned}
        \sortpriv{\indexi}{d} = \{&(\veck, \indexj) \in (\nm) \times \ordernm{\degree-d-1} | \\
     &\veck \leq (\indexi +\indexj)[1]; (\veck,\indexi + \indexj) \in \priv\}.
    \end{aligned}
\end{equation}
We can see it as the set containing those multi-index vectors $\indexj$ that complement a fixed vector $\indexi$ of size $d$ to a multi-index vector of size $\degree$, \ie complementing a monomial of degree $d$ to a monomial of the highest possible degree $\degree$ under the restriction that this monomial has a private coefficient.
The first element of the complementary vector is explicitly given as $\veck$ to facilitate the rest of the notation, since this element determines which ciphertext must be combined with the private coefficient, as in \cref{high:eq:monomial-first-monomial}.

All operations from now on are in $\Z_p$, unless stated otherwise.

\begin{construction}\label{high:const:pfh-ot-mife}
    Let $\phfe = (\phsetup,\allowbreak \phenc,\allowbreak \phkeygen,\allowbreak \phdec)$ be an \acl{ot} \acl{pfh} \acl{mife} scheme for polynomials of degree $D-1$ and $\ife = (\isetup,\allowbreak \ienc,\allowbreak \ikeygen,\allowbreak \idec)$ be an \acl{ot} single-input \acl{fh} \acl{fe} scheme for affine functions. 
    
    \begin{description}
        \item[$\setup(1^\secparam, \funcFamD)$:]
        Conduct the following steps:
        \begin{enumerate}
            \item For all  $ \veci \in \nm$, sample $\mask_{\veci} \samp \Z_p$.
            \item Generate
            \begin{align*}
                (\phmsk, \allowbreak \{\phek_i\}_{i \in [\numCl]},  \allowbreak\phmpk) \gets \allowbreak\phsetup(1^\secparam, \allowbreak \funcFam{n,\{m,p\}}{D-1}).
            \end{align*}
            \item \fhcha{For all $\veci \in \nm$, run $$(\imsk_{\veci}, \iek_{\veci}, \impk_{\veci}) \gets \isetup(1^\secparam, \funcFam{1,\{1,p\}}{1}).$$}
        \end{enumerate}
        Return
        \begin{align*}
            \msk &= (\phmsk, \{\mask_{\veci}, \fhcha{\imsk_{\veci}}\}_{\veci \in \nm}),\\
            \{\ek_i &= (\phek_i, \{\mask_{(i,j)}, \fhcha{\iek_{(i,j)}}\}_{j \in [m]})\}_{i \in [\numCl]},\\
            \mpk &= (\phmpk, \fhcha{\{\impk_{\veci}\}}).
        \end{align*}
    
        \item[$\enc(\eki, \xb_i)$:] Parse $\eki = (\phek_i, \{\mask_{(i,j)}, \fhcha{\iek_{(i,j)}}\}_{j \in [m]})$ and conduct the following steps:
        \begin{enumerate}
            \item For all $j \in[m]$, calculate $\ct_{(i,j)}^{(1)} = \xb_i[j] + \mask_{(i,j)}$.
            \item Run $\ct_i^{(2)} \gets \phenc(\phek_i, \xb_i)$.
            \item \fhcha{For all $j \in [m]$, run $$\ct_{(i,j)}^{(3)} \gets \ienc(\iek_{(i,j)}, \xb_i[j]).$$}
        \end{enumerate}
                    Return $\ct_i = (\{\ct_{(i,j)}^{(1)}\}_{j \in [m]}, \ct_i^{(2)}, \fhcha{\{\ct_{(i,j)}^{(3)}\}_{j \in [m]}})$.

        \item[$\keygen(\msk, f)$:] Parse $\msk=(\phmsk, \{\mask_{\veci},\allowbreak \fhcha{\imsk_{\veci}}\}_{\veci \in \nm})$, identify $f$ with $\{\{\coeff_{\indexi}\}_{\indexi},\allowbreak \priv, \pub\}$ and conduct the following:
        \begin{enumerate}
            \item \fhcha{For all $\indexi \in \ordernm{\degree} \cap \priv$, sample $\alpha_{\indexi} \samp \Z_p$, $\theta_{\indexi} \samp \Z_p$, generate 
            $$\idk_{ \indexi} \gets\ikeygen(\imsk_{\indexi[1]}, \alpha_{\indexi}, -\theta_{\indexi})$$
            and define $\widetilde{\coeff}_\indexi = \coeff_{\indexi} + \alpha_{\indexi}$.}

            \item For all $\indexi \in \ordernm{\degree} \cap \pub$, set $\widetilde{\coeff}_\indexi = \coeff_{\indexi}$.

            \item For $d \in [\degree-1], \indexi \in \ordernm{d}$, set 
            \begin{equation}\label{high:eq:c-hat}
                \begin{aligned}
                    \hat{\coeff}_\indexi =& \sum_{\indexj \in \ordernm{\degree-d}} \coeff_{\indexi + \indexj} \prod_{\vecj \in \indexj} \mask_{\vecj} \prod_{\vecl \in \nm}\binom{\cou{\vecl}{\indexi + \indexj}}{\cou{\vecl}{\indexi}} - \coeff_{\indexi} \\
                \fhcha{+}&\fhcha{\sum_{(\veck, \indexj)\in \sortpriv{\indexi}{d}} (\alpha_{(\veck, \indexi + \indexj)} \mask_{\veck} + \theta_{(\veck, \indexi + \indexj)})\prod_{\vecj \in \indexj}\mask_{\vecj}}
                \fhcha{\prod_{\vecl \in \nm} \binom{\cou{\vecl}{\indexi + \indexj}}{\cou{\vecl}{\indexi}}},
                \end{aligned}
            \end{equation}

            where $\sortpriv{\indexi}{d}$ is defined as in \cref{high:eq:sort-priv}.

            If for all $\indexj \in \ordernm{\degree-d}$, $\indexi + \indexj \in \pub$, $\coeff_{\indexi + \indexj} = 0$ {and ${\indexi} \in \pub$ }, then $\indexi \in \widehat{\pub}$, otherwise $\indexi \in \widehat{\priv}$.

            \item Set
            \begin{align*}
                \hat{\coeff}_{0} &= \sum_{\indexi \in \ordernm{\degree}} \coeff_{\indexi} \prod_{\veci \in \indexi} \mask_{\veci} - \coeff_{0}
                \fhcha{+\sum_{(\veck, \indexi)\in \sortpriv{\emptyset}{0}} (\alpha_{(\veck, \indexi)} \mask_{\veck} + \theta_{(\veck, \indexi)}) \prod_{\veci \in \indexi}\mask_{\veci}}
            \end{align*}

            \item Identify $\hat{f}$ with $(\{\hat{\coeff}_\indexi\}_{\indexi}, \widehat{\priv}, \widehat{\pub})$ and run $$\phdk_f \gets \phkeygen(\phmsk, \hat{f}).$$

            \end{enumerate}

            Return 
          
                $\dk_f = (\fhcha{\{\idk_{{\indexi}}\}_{\indexi \in \ordernm{\degree}\cap \priv}},\phdk_f, \allowbreak \{\widetilde{\coeff}_{\indexi}\}_{\indexi \in \ordernm{\degree}}).$

        \item[$\dec(\dk_f, \{\ct_i\}_{i \in [\numCl]})$:] Parse $\dk_f = (\fhcha{\{\idk_{{\indexi}}\}_{\indexi \in \ordernm{\degree}\cap \priv}},\allowbreak \phdk_f, \{\widetilde{\coeff}_{\indexi}\}_{\indexi \in \ordernm{\degree}})$ and $\ct_i = \allowbreak (\ct_i^{(1)}, \ct_i^{(2)}, \fhcha{\ct_i^{(3)}})$ for all $i \in [\numCl]$. 
        Proceed as follows:
        \begin{enumerate}
            \item \fhcha{For all $\indexi \in \ordernm{\degree}\cap \priv$, compute 
            \begin{align*}
                \fhspace{\hat{r}_{\indexi}} \gets\idec(\idk_{\indexi[1]}, \ct_{\indexi[1]}^{(3)})
            \end{align*}
            and
            $$\fhspace{r_{\indexi} }= (\fhspace{\ct_{\indexi[1]}^{(1)}\cdot \widetilde{\coeff}_{\indexi}} - \fhspace{\hat{r}_{\indexi}})\cdot \prod_{J \in \indexi[2:D]}\ct_J^{(1)}.$$}
            \item For all $\indexi \in \ordernm{\degree}\cap \pub$, compute $$r_{\indexi} = \widetilde{\coeff}_{\indexi}\prod_{J \in \indexi}\ct_J^{(1)}.$$
            
            \item Run $\fhspace{r_2} \gets \phdec(\phdk_f, \{\ct_i^{(2)}\}_{i \in [\numCl]})$.
            \item Compute $\fhspace{r} = \fhspace{\sum_{\indexi} r_{\indexi} - r_2}$ and return $r$.
            
        \end{enumerate}
    \end{description}
\end{construction}

The final step of the decryption, \ie returning $r$ from $\fhspace{r}$, depends heavily on the group $\phfe$ is operating in.
As we use a scheme based on the \ac{ddh} assumption in our concrete instantiation, this last step requires calculating the discrete logarithm.
Thus, the final output needs to be bounded in order for $r$ to be determined in polynomial time.
This does not have to be the case if we use a different $\phfe$ scheme as our base.

\begin{remark}
    A common approach to soften the \ac{ot} restriction is to introduce tags in both ciphertexts and decryption keys \cite{ACSAC:SHZ25,zalonis2026new}. 
    Decryption is only possible if all components share the same tags. 

    \cref{high:const:pfh-ot-mife} can be easily extended to support tags by replacing the truly sampled randomness in $\enc$ and $\keygen$ with the evaluation of appropriately chosen \acp{prf}, which take the tag as one input.
    The true randomness in $\setup$ is replaced by random keys for the respective \ac{prf}, which generally decreases the size of the secret keys.
\end{remark}

\paragraph{Correctness.}

To prove correctness, we need to show that $$\sum_{\indexi \in \ordernm{\degree}} r_{\indexi} = r_2 + f(x_1, \dots, x_{\numCl}).$$
To concentrate on the relevant parts, we write $$b_{(\veck, \indexi + \indexj)} = \alpha_{(\veck, \indexi + \indexj)} \mask_{\veck} + \theta_{(\veck, \indexi + \indexj)}.$$

Assuming that $\phfe$ is correct, it holds that 

\begin{align*}
    r_2 + f(x_1, .., x_{\numCl}) &=\sum_{\substack{d \in [0,\degree]\\\indexi \in \ordernm{d}}} \prod_{\veci \in \indexi} x_{\veci}
        \sum_{\indexj \in \ordernm{\degree-d}} \coeff_{\indexi + \indexj} \prod_{\vecl \in \nm} \binom{\cou{\vecl}{\indexi + \indexj}}{\cou{\vecl}{\indexi}} \prod_{\vecj \in \indexj}\mask_{\vecj}\\
        &+\sum_{\substack{d \in [0,\degree]\\\indexi \in \ordernm{d}}} \prod_{\veci \in \indexi} x_{\veci}\sum_{(\veck, \indexj)\in \sortpriv{\indexi}{d}} b_{(\veck, \indexi + \indexj)} \prod_{\vecl \in \nm} \binom{\cou{\vecl}{\indexi + \indexj}}{\cou{\vecl}{\indexi}} \prod_{\vecj \in \indexj}\mask_{\vecj}\\ 
        &=: z_1 + z_2, 
\end{align*}
where $z_1$ is the upper part of the sum and $z_2$ is the lower part of the sum.

In a similar way, by using the definition of $\ct_{\veci}^{(1)},$ we can also divide the sum over $r_{\indexi}$ as $\sum_{\indexi \in \ordernm{\degree}} r_{\indexi} = r_{z_1} + r_{z_2}$, where
\begin{align*}
    r_{z_1} &:= \sum_{\indexi \in \ordernm{\degree}} \coeff_{\indexi} \prod_{\veci \in \indexi} (x_{\veci} + \mask_{\veci})\\
    r_{z_2} &:= \sum_{\indexi \in \ordernm{\degree}\cap \priv} b_{\indexi} \prod_{\veci \in \indexi[2:\degree]} (x_{\veci} + \mask_{\veci}).
\end{align*} 

All that remains to show is that $r_{z_1} = z_1$ and $r_{z_2} = z_2$.
By combining the sum over $\indexi \in \ordernm{d}$ and $\indexj \in \ordernm{\degree-d}$ over all $d \in [0, \degree]$ into a single sum over $\indexi \in \ordernm{\degree}$, we can instead go over the subsets of $\indexi$ and write 
\begin{align*}
    z_1 = \sum_{\substack{\indexi \in \ordernm{\degree}\\ \indexi' \subseteq \indexi}} \coeff_{\indexi} \prod_{\vecl \in \nm} \binom{\cou{\vecl}{\indexi}}{\cou{\vecl}{\indexi'}}
     \prod_{\veci \in \indexi'} x_{\veci} \prod_{\vecj \in \indexi\setminus \indexi'} \mask_{\vecj}.
\end{align*}

But for a fixed $\indexi' \subseteq \indexi$, we have that
\begin{align*}
    &\prod_{\vecl \in \nm} \binom{\cou{\vecl}{\indexi}}{\cou{\vecl}{\indexi'}}
     \prod_{\veci \in \indexi'} x_{\veci} \prod_{\vecj \in \indexi\setminus \indexi'} \mask_{\vecj}\\
      &= \prod_{\vecl \in \nm} \binom{\cou{\vecl}{\indexi}}{\cou{\vecl}{\indexi'}}
    x_{\vecl}^{\cou{\vecl}{\indexi'}} \mask_{\vecl}^{\cou{\vecl}{\indexi}-\cou{\vecl}{\indexi'}}.
\end{align*}

For fixed $\indexi$, a multi-index vector\ $\indexi' \subseteq \indexi$ is in bijection with its multiplicity vector $(\cou{\vecl}{\indexi'})_{\vecl \in \nm}$, where each entry ranges independently over $[0, \cou{\vecl}{\indexi}]$.
As the summand factorizes over $\vecl \in \nm$, the sum over all such $\indexi'$ is therefore the product over $\vecl \in \nm$ of the independent sums over $\cou{\vecl}{\indexi'}$, \ie
\begin{align*}
    \sum_{\indexi' \subseteq \indexi} &\prod_{\vecl \in \nm} \binom{\cou{\vecl}{\indexi}}{\cou{\vecl}{\indexi'}}
     x_{\vecl}^{\cou{\vecl}{\indexi'}} \mask_{\vecl}^{\cou{\vecl}{\indexi}-\cou{\vecl}{\indexi'}}\\
    = &\prod_{\vecl \in \nm} \sum_{k \in [0, \cou{\vecl}{\indexi}]} \binom{\cou{\vecl}{\indexi}}{k}
     x_{\vecl}^{k} \mask_{\vecl}^{\cou{\vecl}{\indexi}-k}\\
    = &\prod_{\vecl \in \nm} (x_{\vecl} + \mask_{\vecl})^{\cou{\vecl}{\indexi}}
     = \prod_{\veci \in \indexi} (x_{\veci} + \mask_{\veci}),
\end{align*}
where the second equality is the binomial theorem.
Plugging this into $z_1$ yields $r_{z_1} = z_1$ and, by a similar argument, $r_{z_2} = z_2$.

Thus, assuming that $\phfe$ and $\ife$ are correct, it holds that $r = r_{z_1} + r_{z_2} = r_2 + f(x_1, \dots, x_{\numCl})$, which proves the correctness of \cref{high:const:pfh-ot-mife}.

%% file: paper/ph-security.tex
\section{Security Analysis}\label{high:sec:ph-security}

The security of our construction relies on the security of the underlying  \ac{fh} single-input scheme for affine functions, as well as the security of the clean-up \ac{pfh} \ac{mife} scheme for polynomials of degree $\degree - 1$.
It can be proven by the following sequence of games $\game{0} \rightarrow \hybrid{1} \rightarrow \hybrid{2} \rightarrow \hybrid{3} \rightarrow \hybrid{4} \rightarrow \game{1}$ depicted in \crefrange{high:fig:pfh-game-beta}{high:fig:hybrid-4}.
Between consecutive hybrids, we show that the advantage of any adversary $\adv$ is negligible.

First, we briefly describe the main idea of the changes in each step.
To show the indistinguishability of the games, we prove that we can iteratively switch from $\xb^{0}$ to $\xb^{1}$ and from $ {\coeff}_{\indexi}^{0}$ to ${\coeff}_{\indexi}^{1}$.
Recall that for a  \ac{pfh} \ac{mife} scheme, only the private coefficients $ {\coeff}_{\indexi}$ are allowed to differ, while the public ones are the same in both games (see \cref{higher:eq:public-coeff}).

\begin{enumerate}
    \item \cref{high:lem:g0-h1}: First, the evaluation result {that is responsible for the clean-up} in the \ac{pfh} \ac{mife} scheme $\phfe$ is moved to its constant.
              {This decouples the ciphertexts from the randomness used for $\ct^{(1)}$ and to hide the coefficients for the monomials of degree $\degree$.
                  More specifically, we set $\hat{\coeff}_\indexi = -\coeff_\indexi^0$}.
          Note that a coefficient $\hat{\coeff}_\indexi$ can only be public if {$\indexi \in \pub$} and $\hat{\coeff}_\indexi = -\coeff_\indexi^0$ since it requires $\coeff_{\indexi + \indexj} = 0$ for all $\indexj$.
          Thus, this part of the evaluation is already independent of {the randomness to be removed}.
          For all private coefficients that are protected by the \ac{pfh} property, {the information needed to remove the randomness can be encoded into the constant value.}

          This switch is possible by relying on the security of $\phfe$.

    \item \Cref{high:lem:h1-h2}: The step from \hybrid{1} to \hybrid{2} describes the switch from $\xb^{0}$ to $\xb^{1}$ in the $ \ct^{(1)}$ elements, as well as the switch for the private coefficients $\widetilde{\coeff}_{\indexi}$ of the monomials with exactly degree $\degree$.
          Both of the switches are protected by the added random values, which serve as \ac{otp} encryptions.

          Since the evaluation of $\phfe$ is encoded in the constant, the change in the components can be incorporated directly into the constant without compromising the overall evaluation of the scheme.

    \item \Cref{high:lem:h2-h3}: In this step, the plaintexts $\x_{i}^{0}[j]$ in the \ac{fh} single-input scheme $\ife$ are iteratively replaced by $\x_{i}^{1}[j]$.
          To avoid leakage to the adversary, the evaluations of the $\ife$ scheme have to remain the same, which is achieved by encoding the necessary information in the hidden constant coefficient of the $\ife$ scheme.
          The security follows from the security of the \ac{fh} single-input scheme $\ife$.

    \item \Cref{high:lem:h3-h4}: Lastly, it remains to switch from $\beta = 0$ to $\beta = 1$ in the $\phfe$ scheme, which can be achieved by relying on the security of the \ac{pfh} \ac{mife} scheme $\phfe$ and the admissibility requirement in \cref{higher:eq:admissibility}.
\end{enumerate}

\begin{algorithm}[t]
    \begin{oraclebox}
        \oraclehead{$\oracle.\enc(\xb_i^0, \xb_i^1, i)$}
        \ensuremath{\forall j \in [m]: \ct_{(i,j)}^{(1)} = \xb_i^{\beta}[j] + \mask_{(i,j)}}\;
        \ensuremath{\ct_i^{(2)} \gets \phenc(\phek_i, \xb_i^{\beta})}\;
        \ensuremath{\forall j \in [m]: \ct_{(i,j)}^{(3)} \gets                 \ienc(\iek_{(i,j)}, \xb^{\beta}_i[j])}\;
        \ensuremath{\text{\KwRet} \ct_i =(\{\ct_{(i,j)}^{(1)}\}_{j \in [m]}, \ct_i^{(2)}, \{\ct_{(i,j)}^{(3)}\}_{j \in [m]})}\;
        \;
        \oraclehead{$\oracle.\keygen(f^0, f^1)$}
        \ensuremath{\forall  \indexi \in \ordernm{\degree} \cap \priv: \alpha_{\indexi}, \theta_{\indexi} \samp \Z_p,}\;
        \ensuremath{\quad \idk_{ \indexi} \gets\ikeygen(\imsk_{\indexi[1]}, \alpha_{\indexi}, -\theta_{ \indexi})}\;
        \ensuremath{\quad \widetilde{\coeff}_{\indexi} = \coeff^\beta_{\indexi} + \alpha_{\indexi}}\;
        \ensuremath{\forall  \indexi \in \ordernm{\degree} \cap \pub: \widetilde{\coeff}_{\indexi} = \coeff^\beta_{\indexi}}\;
        \ensuremath{\forall d \in [\degree-1], \indexi \in \ordernm{d}:}\;
        \ensuremath{\quad \hat{\coeff}_\indexi = \sum_{\indexj \in \ordernm{\degree-d}} \coeff^{\beta}_{\indexi + \indexj} \prod_{ \veck \in \indexj}  \mask_{\veck}}
        \ensuremath{ \cdot \prod_{\vecl \in \nm} \binom{\cou{\vecl}{\indexi + \indexj}}{\cou{\vecl}{\indexi}}  - \coeff^{\beta}_{\indexi}}\;
        \ensuremath{\quad \quad +\sum_{(\veck, \indexj)\in \sortpriv{\indexi}{d}} (\alpha_{(\veck, \indexi + \indexj)} \mask_{\veck} + \theta_{(\veck, \indexi + \indexj)}) \prod_{J \in \indexj}\mask_J}
        \ensuremath{ \cdot \prod_{\vecl \in \nm} \binom{\cou{\vecl}{\indexi + \indexj}}{\cou{\vecl}{\indexi}}}\;
        \ensuremath{\hat{\coeff}_{0} = \sum_{\indexi \in \ordernm{\degree}} \coeff^{\beta}_{\indexi} \prod_{K \in \indexi} \mask_K - \coeff_{0}^{\beta}+\sum_{ (\veck, \indexj)\in \sortpriv{\emptyset}{d}} (\alpha_{(\veck, \indexj)} \mask_{\veck} + \theta_{(\veck, \indexj)}) \prod_{J \in \indexj}\mask_{\vecj}}\;
        \ensuremath{\phdk_f \gets \phkeygen(\phmsk, (\{\hat{\coeff}_\indexi\}_{\indexi}, \hat{\coeff}_0))}\;
        \ensuremath{\text{\KwRet} \dk_f =(\{\idk_{\indexi}\}_{\indexi \in \ordernm{\degree}\cap \priv}, \phdk_f,\{\widetilde{\coeff}_{\indexi}\}_{\indexi \in \ordernm{\degree}})}\;
    \end{oraclebox}
    \caption{Game $\game{\beta}$ for $\beta \in \{0,1\}$.}\label{high:fig:pfh-game-beta}
\end{algorithm}

\begin{theorem}
    \Cref{high:const:pfh-ot-mife} is semi-adaptive $\ot$-$\pfh$-$\ind$-secure according to \cref{high:def:security-nmife} for the class of degree $\degree$ polynomials $\funcFamD$, provided that $\ife$ is $\ot$-$\fh$-$\ind$-secure for $\funcFam{1,\{1,p\}}{1}$ and $\phfe$ is $\ot$-$\pfh$-$\ind$-secure for $\funcFam{n,\{m,p\}}{\degree-1}$.
\end{theorem}

\begin{proof}
    Lemmas \ref{high:lem:g0-h1} to \ref{high:lem:h3-h4} show that an adversary has negligible advantage in distinguishing between each of the hybrid games going from $\game{0}$ to $\hybrid{4}$.
    The only difference between $\hybrid{4}$ and $\game{1}$ is that instead of $\theta_{\indexi}$, $\widetilde{\theta}_{\indexi}$ is used for all $\indexi \in \ordernm{\degree}$.
    However, as $\theta_{\indexi} \samp \Z_p$ for all $\indexi \in \ordernm{\degree}$, it holds that both are uniformly distributed, so the two games are indistinguishable and the theorem follows.
\end{proof}

\begin{algorithm}[t]
    \begin{oraclebox}
        \oraclehead{$\oracle.\enc(\xb_i^0, \xb_i^1, i)$}
        \ensuremath{\forall j \in [m]: \ct_{(i,j)}^{(1)} = \xb_i^{0}[j] + \mask_{(i,j)}}\;
        \ensuremath{\ct_i^{(2)} \gets \phenc(\phek_i, \xb_i^{0})}\;
        \ensuremath{\forall j \in [m]: \ct_{(i,j)}^{(3)} \gets \ienc(\iek_{(i,j)}, \xb^{0}_i[j])}\;
        \ensuremath{\text{\KwRet} \ct_i =(\{\ct_{(i,j)}^{(1)}\}_{j \in [m]}, \ct_i^{(2)}, \{\ct_{(i,j)}^{(3)}\}_{j \in [m]})}\;
        \;
        \oraclehead{$\oracle.\keygen(f^0, f^1)$}
        \ensuremath{\forall  \indexi \in \ordernm{\degree} \cap \priv: \alpha_{\indexi}, \theta_{\indexi} \samp \Z_p,}\;
        \ensuremath{\quad \idk_{ \indexi} \gets\ikeygen(\imsk_{\indexi[1]}, \alpha_{\indexi}, -\theta_{ \indexi})}\;
        \ensuremath{\quad \widetilde{\coeff}_{\indexi} = \coeff^{0}_{\indexi} + \alpha_{\indexi}}\;
        \ensuremath{\forall  \indexi \in \ordernm{\degree} \cap \pub: \widetilde{\coeff}_{\indexi} = \coeff^{0}_{\indexi}}\;
        \ensuremath{\forall d \in [\degree-1], \indexi \in \ordernm{d}: \text{{$\hat{\coeff}_\indexi$}} = \marked{-\coeff_{\indexi}^{0}}}\;
        \ensuremath{\marked{ \forall \indexi \in \ordernm{\degree}\cap \priv:}}\;
        \ensuremath{\quad \marked{\hat{r}_{\indexi} = \xb_{\indexi[1]}^{0} \alpha_{\indexi} - \theta_{\indexi}}}\;
        \ensuremath{\quad \marked{r_{\indexi} = (\ct_{\indexi[1]}^{(1)}\cdot \widetilde{\coeff}_{\indexi} - \hat{r}_{\indexi})\cdot \prod_{J \in \indexi[2:\degree]}\ct_J^{(1)}}}\;
        \ensuremath{\marked{\forall \indexi \in \ordernm{\degree}\cap \pub: r_{\indexi} = \widetilde{\coeff}_{\indexi}\prod_{J \in \indexi}\ct_J^{(1)}}}\;
        \ensuremath{\hat{\coeff}_{0} = \marked{\sum_{\indexi \in \ordernm{\degree}} r_{\indexi} - f^{{\degree}}(\xb^0) - \coeff_0^0}}\;
        \ensuremath{\phdk_f \gets \phkeygen(\phmsk, (\{\hat{\coeff}_\indexi\}_{\indexi}, \hat{\coeff}_0))}\;
        \ensuremath{\text{\KwRet} \dk_f =(\{\idk_{\indexi}\}_{\indexi \in \ordernm{\degree}\cap \priv}, \phdk_f,\{\widetilde{\coeff}_{\indexi}\}_{\indexi \in \ordernm{\degree}})}\;
    \end{oraclebox}
    \caption{Hybrid game $\hybrid{1}$, {where $f^{\degree}$ evaluates only the monomials of degree $\degree$}.}\label{high:fig:hybrid-1}
\end{algorithm}

\begin{lemma}\label{high:lem:g0-h1}
    For any \ppt adversary \adv, there exists a \ppt adversary \bdv~such that $\advantage_{\adv}^{\game{0} \leftrightarrow \hybrid{1}}(\lambda) \leq \advantage^{\phfe}_{\bdv}(\lambda)$.
\end{lemma}

\begin{proof}
    It is straightforward to see that the only change between $\game{0}$ and $\hybrid{1}$ is in the $\phfe$ scheme, thus \bdv~can simulate the view of \adv~if all of their own oracle queries are admissible.
    By the correctness of \phfe, it holds that $r_2 = \sum_{\indexi \in \ordernm{\degree}} r_{\indexi}-f(\xb^0)$ in $\game{0}$, but also in $\hybrid{1}$ by construction, as the $\phfe$ scheme evaluates to the constant {plus the negated evaluation of $f$ on all monomials smaller than $\degree$}.
    In addition, a change only occurs in the private coefficients as the condition for $\hat{\coeff}_{\indexi}$ to be part of $\widehat{\pub}$ is that for all $\indexj \in \ordernm{\degree-d}$, (1) $\indexi + \indexj \in \pub$, and (2) $\coeff_{\indexi + \indexj}=0$.
    This means that $\hat{\coeff}_{\indexi} = -\coeff_{\indexi}^0$, because in \cref{high:eq:c-hat}, we only have to consider the first part of the sum by (1), which evaluates to 0 by (2).
    Thus, \bdv~is admissible and can perfectly simulate \adv's view.
\end{proof}

\begin{algorithm}[t]
    \begin{oraclebox}
        \oraclehead{$\oracle.\enc(\xb_i^0, \xb_i^1, i)$}
        \ensuremath{\forall j \in [m]: \ct_{(i,j)}^{(1)} = \marked{\xb_i^{1}[j]} + \mask_{(i,j)}}\;
        \ensuremath{\ct_i^{(2)} \gets \phenc(\phek_i, \xb_i^{0})}\;
        \ensuremath{\forall j \in [m]: \ct_{(i,j)}^{(3)} \gets \ienc(\iek_{(i,j)}, \xb^{0}_i[j])}\;
        \ensuremath{\text{\KwRet} \ct_i =(\{\ct_{(i,j)}^{(1)}\}_{j \in [m]}, \ct_i^{(2)}, \{\ct_{(i,j)}^{(3)}\}_{j \in [m]})}\;
        \;
        \oraclehead{$\oracle.\keygen(f^0, f^1)$}
        \ensuremath{\forall  \indexi \in \ordernm{\degree} \cap \priv: \alpha_{\indexi}, \theta_{\indexi} \samp \Z_p,}\;
        \ensuremath{\quad \idk_{ \indexi} \gets\ikeygen(\imsk_{\indexi[1]}, \alpha_{\indexi} \marked{+ \coeff^1_{\indexi} - \coeff^0_{\indexi}}, -\theta_{ \indexi})}\;
        \ensuremath{\quad \widetilde{\coeff}_{\indexi} = \marked{\coeff^1_{\indexi} + \alpha_{\indexi}}}\;
        \ensuremath{\forall  \indexi \in \ordernm{\degree} \cap \pub: \widetilde{\coeff}_{\indexi} = \coeff^{0}_{\indexi}}\;
        \ensuremath{\forall d \in [\degree-1], \indexi \in \ordernm{d}: \hat{\coeff}_\indexi ={-\coeff_{\indexi}^{0}}}\;
        \ensuremath{\forall \indexi \in \ordernm{\degree} \cap \priv:}\;
        \ensuremath{\quad \hat{r}_{\indexi} = \xb_{\indexi[1]}^{0} (\marked{\coeff^1_{\indexi} - \coeff^{0}_{\indexi} + \alpha_{\indexi}}) - \theta_{\indexi}}\;
        \ensuremath{\quad r_{\indexi} = (\ct_{\indexi[1]}^{(1)}\cdot \widetilde{\coeff}_{\indexi} - \hat{r}_{\indexi})\cdot \prod_{J \in \indexi[2:\degree]}\ct_J^{(1)}}\;
        \ensuremath{\forall \indexi \in \ordernm{\degree}\cap \pub: r_{\indexi} = \widetilde{\coeff}_{\indexi}\prod_{J \in \indexi}\ct_J^{(1)}}\;
        \ensuremath{\hat{\coeff}_{0} = \sum_{\indexi \in \ordernm{\degree}} r_{\indexi} - f^{\degree}(\xb^0) - \coeff_0^0}\;
        \ensuremath{\phdk_f \gets \phkeygen(\phmsk, (\{\hat{\coeff}_\indexi\}_{\indexi}, \hat{\coeff}_0))}\;
        \ensuremath{\text{\KwRet} \dk_f =(\{\idk_{\indexi}\}_{\indexi \in \ordernm{\degree}\cap \priv}, \phdk_f,\{\widetilde{\coeff}_{\indexi}\}_{\indexi \in \ordernm{\degree}})}\;
    \end{oraclebox}
    \caption{Hybrid game $\hybrid{2}$, where $f^{\degree}$ evaluates only the monomials of degree $\degree$.}\label{high:fig:hybrid-2}
\end{algorithm}

\begin{lemma}\label{high:lem:h1-h2}
    For any adversary \adv, $\advantage_{\adv}^{\hybrid{1} \leftrightarrow \hybrid{2}}(\lambda) = 0$.
\end{lemma}

\begin{proof}
    The lemma follows through a distributional argument.
    Assume there exists an adversary \adv~such that  $\advantage_{\adv}^{\hybrid{1} \leftrightarrow \hybrid{2}}(\lambda) > 0$. Then there would be an adversary $\bdv$ that could distinguish $\distr_0 \coloneqq(\{\xb_{\veci}^{0} + \mask_{\veci}\}, \{\coeff_{\indexi}^{0} + \alpha_{\indexi}\})$ and $\distr_1\coloneqq(\{\xb_{\veci}^{1} + \mask_{\veci}\}, \{\coeff_{\indexi}^{1} + \alpha_{\indexi}\})$ using $\adv$ as an oracle in the following manner.

    Naturally, $\{\xb_{\veci}^{\beta} + \mask_{\veci}\}$ is used to create $\{\ct_{\veci}^{(1)}\}$ and $\{\coeff_{\indexi}^{\beta} + \alpha_{\indexi}\}$ to create $\widetilde{\coeff}_{\indexi}.$
    As the construction of $f_{\indexi}$ and $\hat{\coeff}_\indexi$ requires the knowledge of the masking value $\alpha_{\indexi}$, given either $\{\widetilde{\coeff}_{\indexi} = \coeff_{\indexi}^{0} + \alpha_{\indexi}\}$ or $\{\widetilde{\coeff}_{\indexi} = \coeff_{\indexi}^{1} + \alpha_{\indexi}\}$, $\bdv$ can calculate $\widetilde{\coeff}_{\indexi} - \coeff_{\indexi}^{0}$ and use the respective value wherever $\alpha_{\indexi}$ is needed, thus perfectly simulating both hybrids.

    However, as $\mask_{\veci}, \alpha_{\veci} \samp \Z_p$ are randomly sampled, $\distr_0$ and $\distr_1$ share the same distribution and are thus indistinguishable.
    This means that $\advantage_{\bdv}(\secparam) = 0$ for any $\bdv$, contradicting $\advantage_{\adv}^{\hybrid{1} \leftrightarrow \hybrid{2}}(\lambda) > 0$, which concludes the lemma.
\end{proof}

\begin{algorithm}[t]
    \begin{oraclebox}
        \oraclehead{$\oracle.\enc(\xb_i^0, \xb_i^1, i)$}
        \ensuremath{\forall j \in [m]: \ct_{(i,j)}^{(1)} = \xb_i^{1}[j] + \mask_{(i,j)}}\;
        \ensuremath{\ct_i^{(2)} \gets \phenc(\phek_i, \xb_i^{0})}\;
        \ensuremath{\forall j \in [m]: \ct_{(i,j)}^{(3)} \gets \ienc(\iek_{(i,j)}, \marked{\xb^{1}_i[j]})}\;
        \ensuremath{\text{\KwRet} \ct_i =(\{\ct_{(i,j)}^{(1)}\}_{j \in [m]}, \ct_i^{(2)}, \{\ct_{(i,j)}^{(3)}\}_{j \in [m]})}\;
        \;
        \oraclehead{$\oracle.\keygen(f^0, f^1)$}
        \ensuremath{\forall  \indexi \in \ordernm{\degree} \cap \priv: \alpha_{\indexi}, \theta_{\indexi} \samp \Z_p,}\;
        \ensuremath{\quad \marked{\widetilde{\theta}_{\indexi} := \theta_{\indexi} - \xb_{\indexi[1]}^{0}(\alpha_{\indexi} - \coeff^1_{\indexi} + \coeff^0_{\indexi}) + \xb_{\indexi[1]}^{1}\alpha_{\indexi} }}\;
        \ensuremath{\quad \idk_{ \indexi} \gets\ikeygen(\imsk_{\indexi[1]}, \marked{\alpha_{\indexi}, -\widetilde{\theta}_{\indexi}})}\;
        \ensuremath{\forall  \indexi \in \ordernm{\degree} \cap \pub: \widetilde{\coeff}_{\indexi} = \marked{\coeff^{1}_{\indexi}}}\;
        \ensuremath{\forall d \in [\degree-1], \indexi \in \ordernm{d}: \hat{\coeff}_\indexi = {-\coeff_{\indexi}^{0}}}\;
        \ensuremath{\forall \indexi \in \ordernm{\degree} \cap \priv:}\;
        \ensuremath{\quad \hat{r}_{\indexi} = \xb_{\indexi[1]}^{0} (\coeff^1_{\indexi} - \coeff^{0}_{\indexi} + \alpha_{\indexi}) - \theta_{\indexi}}\;
        \ensuremath{\quad r_{\indexi} = (\ct_{\indexi[1]}^{(1)}\cdot \widetilde{\coeff}_{\indexi} - \hat{r}_{\indexi})\cdot \prod_{J \in \indexi[2:\degree]}\ct_J^{(1)}}\;
        \ensuremath{\forall \indexi \in \ordernm{\degree}\cap \pub: r_{\indexi} = \widetilde{\coeff}_{\indexi}\prod_{J \in \indexi}\ct_J^{(1)}}\;
        \ensuremath{\hat{\coeff}_{0} = \sum_{\indexi \in \ordernm{\degree}} r_{\indexi} - f^{\degree}(\xb^0) - \coeff_0^0}\;
        \ensuremath{\phdk_f \gets \phkeygen(\phmsk, (\{\hat{\coeff}_\indexi\}_{\indexi}, \hat{\coeff}_0))}\;
        \ensuremath{\text{\KwRet} \dk_f =(\{\idk_{\indexi}\}_{\indexi \in \ordernm{\degree}\cap \priv}, \phdk_f,\{\widetilde{\coeff}_{\indexi}\}_{\indexi \in \ordernm{\degree}})}\;
    \end{oraclebox}
    \caption{Hybrid game $\hybrid{3}$, where $f^{\degree}$ evaluates only the monomials of degree $\degree$.}\label{high:fig:hybrid-3}
\end{algorithm}

\begin{lemma}\label{high:lem:h2-h3}
    For any \ppt adversary \adv, there exists a \ppt adversary \bdv~such that $\advantage_{\adv}^{\hybrid{2} \leftrightarrow \hybrid{3}}(\lambda) \leq \advantage^{\ife}_{\bdv}(\lambda)$.
\end{lemma}

\begin{proof}
    The only change between $\hybrid{2}$ and $\hybrid{3}$ is in the $\ife$ scheme, thus \bdv~can simulate the view of \adv~if all of their own oracle queries are admissible.
    In $\hybrid{2}$, we have that
    \begin{align*}
        \idec & (\idk_{\indexi}, \ct_I^{(3)}) = \xb_{\indexi[1]}^0 (\alpha_{\indexi} + \coeff^{1}_{\indexi} - \coeff^{0}_{\indexi}) - \theta_{\indexi}             \\
              & = \xb_I^1 \alpha_{\indexi} - \theta_{\indexi} +\xb_I^0 (\alpha_{\indexi} + \coeff^{1}_{\indexi} - \coeff^{0}_{\indexi}) - \xb_I^1 \alpha_{\indexi}
    \end{align*}
    for all $\indexi \in \ordernm{\degree}\cap \priv$,
    which is exactly the evaluation of $\ife$ in $\hybrid{3}$.
    Further, by the admissibility of \adv, it holds that $\coeff_{\indexi}^{0} = \coeff_{\indexi}^{1}$ for $\indexi \in \pub$.
    Thus, \bdv~is admissible and can simulate \adv's view.
\end{proof}

\begin{lemma}\label{high:lem:h3-h4}
    For any \ppt adversary \adv, there exists a \ppt adversary \bdv~such that $\advantage_{\adv}^{\hybrid{3} \leftrightarrow \hybrid{4}}(\lambda) \leq \advantage^{\phfe}_{\bdv}(\lambda)$.
\end{lemma}

\begin{proof}
    The only change between $\hybrid{3}$ and $\hybrid{4}$ is in the $\phfe$ scheme, thus \bdv~can simulate the view of \adv~if all of their own oracle queries are admissible.
    By the correctness of the construction, it holds that $r_2 = \sum_{\indexi \in \ordernm{\degree}} r_{\indexi}-f(\xb^1)$ in $\hybrid{4}$ and $r_2 = \sum_{\indexi \in \ordernm{\degree}} r_{\indexi}-f(\xb^0)$ in $\hybrid{3}$.
    However, by the admissibility of \adv, it holds that $f(\xb^0) = f(\xb^1)$, thus \bdv~is admissible and can simulate \adv's view.
\end{proof}

\begin{algorithm}[t]
    \begin{oraclebox}
        \oraclehead{$\oracle.\enc(\xb_i^0, \xb_i^1, i)$}
        \ensuremath{\forall j \in [m]: \ct_{(i,j)}^{(1)} = \xb_i^{1}[j] + \mask_{(i,j)}}\;
        \ensuremath{\ct_i^{(2)} \gets \phenc(\phek_i, \marked{\xb_i^{1}})}\;
        \ensuremath{\forall j \in [m]: \ct_{(i,j)}^{(3)} \gets \ienc(\iek_{(i,j)}, \xb^{1}_i[j])}\;
        \ensuremath{\text{\KwRet} \ct_i =(\{\ct_{(i,j)}^{(1)}\}_{j \in [m]}, \ct_i^{(2)}, \{\ct_{(i,j)}^{(3)}\}_{j \in [m]})}\;
        \;
        \oraclehead{$\oracle.\keygen(f^0, f^1)$}
        \ensuremath{\forall  \indexi \in \ordernm{\degree} \cap \priv: \alpha_{\indexi}, \theta_{\indexi} \samp \Z_p,}\;
        \ensuremath{\quad \widetilde{\theta}_{\indexi} := \theta_{\indexi} - \xb_{\indexi[1]}^{0}(\alpha_{\indexi} - \coeff^1_{\indexi} + \coeff^0_{\indexi}) + \xb_{\indexi[1]}^{1}\alpha_{\indexi}}\;
        \ensuremath{\quad \idk_{ \indexi} \gets\ikeygen(\imsk_{\indexi[1]}, \alpha_{\indexi}, -\widetilde{\theta}_{ \indexi})}\;
        \ensuremath{\quad \widetilde{\coeff}_{\indexi} = \coeff^1_{\indexi} + \alpha_{\indexi}}\;
        \ensuremath{\forall  \indexi \in \ordernm{\degree} \cap \pub: \widetilde{\coeff}_{\indexi} = \coeff^{1}_{\indexi}}\;
        \ensuremath{\forall d \in [\degree-1], \indexi \in \ordernm{d}:}\;
        \ensuremath{\quad \hat{\coeff}_\indexi = \marked{\sum_{\indexj \in \ordernm{\degree-d}} \coeff^{1}_{\indexi + \indexj} \prod_{ \veck \in \indexj}  \mask_{\veck}}}
        \ensuremath{ \marked{\cdot \prod_{\vecl \in \nm} \binom{\cou{\vecl}{\indexi + \indexj}}{\cou{\vecl}{\indexi}}  - \coeff^{1}_{\indexi}}}\;
        \ensuremath{\quad \quad \marked{+\sum_{(\veck, \indexj)\in \sortpriv{\indexi}{d}} (\alpha_{(\veck, \indexi + \indexj)} \mask_{\veck} + \widetilde\theta_{(\veck, \indexi + \indexj)}) \prod_{J \in \indexj}\mask_J}}
        \ensuremath{ \marked{\cdot \prod_{\vecl \in \nm} \binom{\cou{\vecl}{\indexi + \indexj}}{\cou{\vecl}{\indexi}}}}\;
        \ensuremath{\hat{\coeff}_{0} = \marked{\sum_{\indexi \in \ordernm{\degree}} \coeff^{1}_{\indexi} \prod_{K \in \indexi} \mask_K - \coeff_{0}^{1}}}\;
        \ensuremath{\quad \marked{+\sum_{ (\veck, \indexj)\in \sortpriv{\emptyset}{d}} (\alpha_{(\veck, \indexj)} \mask_{\veck} + \widetilde\theta_{(\veck, \indexj)}) \prod_{J \in \indexj}\mask_{\vecj}}}\;
        \ensuremath{\phdk_f \gets \phkeygen(\phmsk, (\{\hat{\coeff}_\indexi\}_{\indexi}, \hat{\coeff}_0))}\;
        \ensuremath{\text{\KwRet} \dk_f =(\{\idk_{\indexi}\}_{\indexi \in \ordernm{\degree}\cap \priv}, \phdk_f,\{\widetilde{\coeff}_{\indexi}\}_{\indexi \in \ordernm{\degree}})}\;
    \end{oraclebox}
    \caption{Hybrid game $\hybrid{4}$.}\label{high:fig:hybrid-4}
\end{algorithm}

%% file: paper/ddh-als.tex
\section{Affine Function-Hiding Multi-Input Functional Encryption Scheme}\label{high:sec:ddh-als}

Our construction, presented above, can be built recursively using a single-input \ac{ot} \ac{fh} scheme and an \ac{ot} \ac{fh} \ac{mife} scheme for affine functions.
Both such constructions already exist. However, to the best of our knowledge, most of those schemes are based on pairing groups.
One advantage of those schemes is that they are not limited to one ciphertext per client, which can be desirable in some use cases.
As we focus on the \ac{ot} setting, this flexibility is unnecessary for our building blocks and only costs efficiency.

The only exception we are aware of is the \ac{ot} \ac{fh} \ac{mife} scheme of \cite{shz26}, which is based on the \ac{lwe} assumption.
The question remains whether we can build a more efficient \ac{ot} \ac{fh} \ac{mife} scheme for affine functions.

In this section, we show how to construct such a scheme based on the \ac{ddh} assumption, which includes the special case of a single-input \ac{fh} scheme if the number of slots $\numCl$ is set to $1$.
At its core it relies on the security of the single-input \ac{ipfe} scheme of \cite{C:AgrLibSte16} based on the \ac{ddh} assumption (see \cref{high:def:ddh}), in the following dubbed \als, which we briefly describe in \cref{high:sec:ddh-als-plain}.

\begin{construction}\label{high:const:ddh-als}
    \leavevmode
    \begin{description}
        \item[$\setup(1^\secparam, \funcFam{\numCl, \{ \attr, p\}}{1})$:]
        Choose a cyclic group $\group$ with prime modulus $p > 2^{\secparam}$ with generators $g,h \in \group$, and proceed as follows.
        \begin{enumerate}
            \item For all $i \in [\numCl], j \in [\attr+1]$, sample $s_{i,j}, t_{i,j} \sampleuniform \Z_p$.
            \item For all $i \in [\numCl]$, sample $\bs \mask_i \sampleuniform \Z_p^{\attr}$ and set $$\eki = (\bs\mask_i, \{(s_{i,j}, t_{i,j})\}_{j \in [\attr+1]}).$$
            \item Compute $h_{i,j} = g^{s_{i,j}} h^{t_{i,j}}$ and set $$\msk = (\{\bs\mask_i\}_{i \in [\numCl]}, \{h_{i,j}\}_{i \in [\numCl], j \in [\attr+1]}).$$
            \item Return $(\msk, \{\eki\}_{i \in [\numCl]}, \mpk = \{\group, g, h\})$.
        \end{enumerate}
        \item[$\enc(\eki, \vec x_i)$:] For $\vec x_i \in \Z_p^{\attr}$, parse $\eki = (\bs\mask_i, \allowbreak \{(s_{i,j}, t_{i,j})\}_{j \in [\attr+1]})$.
              Compute $\ct_i^{(1)} = (\vec x_i + \bs \mask_i, 1)$ and
        \begin{align*}
                  \ct_i^{(2)} = (  \sum_{j \in [\attr]} s_{i,j}(\vec x_i[j] + \bs\mask_i[j])+ s_{i,\attr+1},  
                                   \sum_{j \in [\attr]} t_{i,j}(\vec x_i[j] + \bs\mask_i[j])+ t_{i,\attr+1}).
        \end{align*}

        Return $\ct_i = (\ct_i^{(1)}, \ct_i^{(2)})$.
        \item[$\keygen(\msk, (\vec y, \coeff_0))$:] Let $\vec y = (\vec y_1, \dots, \vec y_{\numCl}) \in \Z_p^{\attr\cdot \numCl}$ and $\coeff_0 \in \Z_p$.
        \begin{enumerate}
            \item Sample  $\alpha_i \sampleuniform \Z_p$ for all $i\in [\numCl]$ such that $\sum_{i \in [\numCl]} \alpha_i = \coeff_0$.
                  \item Sample $\theta \sampleuniform \Z_p$ and compute $C=g^{\theta}, D = h^{\theta}$.
            \item For all $i \in [\numCl]$, set $\hat{\vec y}_i = (\vec y_i, - \scalar{\vec y_i}{\bs\mask_i} + \alpha_i)$ and compute $$\dk_i = \{E_{i,j} = g^{\hat{\vec y}_i [j]}\cdot h_{i,j}^{\theta}\}_{j \in [\attr+1]}.$$
                  \item Return $\dk_{\vec y} = (\{E_{i,j}\}_{i \in [\numCl], j \in [\attr+1]}, C, D)$.
        \end{enumerate}
        \item[$\dec(\dk_{\vec y}, \{\ct_i\}_{i \in [\numCl]})$:] Parse $\dk_{\vec y} = (\{E_{i,j}\}_{i \in [\numCl], j \in [\attr+1]},\allowbreak C, D)$ and $\ct_i = (\ct_i^{(1)}, \ct_i^{(2)})$ for all $i \in [\numCl]$.
        Compute and return
        \begin{align*}
                  z= \prod_{i \in [\numCl]} \frac{\prod_{j \in [\attr+1]} E_{i,j}^{\ct_i^{(1)}[j]} }{C^{\ct_i^{(2)}[1]} \cdot D^{\ct_i^{(2)}[2]}}.
              \end{align*}
    \end{description}
\end{construction}


\paragraph{Correctness.}
\Cref{high:const:ddh-als} is correct in $\group$, as by design it holds that
\begin{align*}
    \prod_{j \in [\attr+1]} &E_{i,j}^{\ct_i^{(1)}[j]}
    =  (g^{\hat{\vec y}_i [\attr+1]}\cdot h_{i,\attr+1}^{\theta})  \prod_{j \in [\attr]} (g^{{\vec y}_i [j]}\cdot h_{i,j}^{\theta})^{(\vec x_i[j] + \bs\mask_i [j])}                              \\
    = & g^{\scalar{\vec y_i}{\vec x_i + \bs \mask_i}-\scalar{\vec y_i}{\bs\mask_i}+  \alpha_i} \cdot g^{\sum_{j \in [\attr]}\theta s_{i,j}(\vec x_i[j] + \bs \mask_i [j]) + \theta s_{i, \attr+1}} \\
     & \cdot h^{\sum_{j \in [\attr]}\theta t_{i,j}(\vec x_i[j] + \bs \mask_i [j]) + \theta t_{i, \attr+1}},
\end{align*}
where the middle factor is exactly $C^{\ct_i^{(2)}[1]} $ and the last $ D^{\ct_i^{(2)}[2]}.$
Moreover, since $\sum_{i \in [\numCl]} \alpha_i =   c_0$ it holds that the overall product yields $g^{\scalar{\vec y}{\vec x} + c_0} $.

For correctness in $\Z_p$, we require that $r = \scalar{\vec y}{\vec x} + c_0$ lies in a polynomial bound $[-B, B]$, such that the search step will correctly output $r$.

\paragraph{Security.}

\begin{theorem}\label{high:thm:secddhMIFE}
    \cref{high:const:ddh-als} is semi-adaptive $\ot$-$\fh$-$\ind$-secure for the class of affine functions $\funcFam{\numCl, \{\attr, p\} }{1}$, provided that \cref{high:const:single-input-fh-ddh} is semi-adaptive $\ot$-$\fh$-$\ind$-secure for $\funcFam{1, \{\attr, p\}}{1}$.
\end{theorem}

This can be proven by first reducing it to a simpler single-input \ac{ot} \ac{fh} \ac{fe} scheme for affine functions (\cref{high:const:single-input-fh-ddh}), whose security can in turn be reduced to that of \cref{high:const:ddh-als-plain}, \ie the scheme proposed in \cite{C:AgrLibSte16}.
The core \cref{high:const:ddh-als} is built using standard techniques to convert a single-input \ac{fh} \ac{fe} scheme to a \ac{mife} scheme \cite{PKC:DatOkaTom18}.
Namely, it generates $\numCl$ independent instances of this scheme and prevents the leakage of the individual results by incorporating a secret sharing of zero.

To reduce the sizes of the master secret key and decryption key and the computational overhead, we let all clients share the same generators $g, h$ and the same $C= g^{\theta}$, $D= h^{\theta}$.
Note that even though an adversary against the single-input variant does not know $\theta$, they can still create the decryption keys for all other clients by calculating $C^{s_{i,j}}D^{t_{i,j}} = h_{i,j}^{\theta}$ to simulate the view of an adversary against \cref{high:const:ddh-als}, where only the message and function of one client are changed.
{The full proof can be found in \cref{high:sec:sec-ddh-mife}.}


%% file: paper/experiments.tex
\section{Experimental Results}\label{high:sec:experiments}

In the following, we show the feasibility of our construction\footnote{The code can be found at \url{https://github.com/JasZal/enjoyingTheHigh.git}.}.
All the experiments are performed on a virtual machine with access to 160 GB of DDR-3 memory and 24 CPU threads and are implemented on top of the forked and extended \emph{gofe} library \cite{gofeforked}.
To benchmark our construction, we measure the runtime of all algorithms across a range of polynomial degrees, for both the fully \acl{fh} (solid lines) and non-\acl{fh} (dashed lines) variants.

\begin{figure}[H]
    \centering
    \begin{subfigure}[t]{0.48\linewidth}
        \centering
        \includegraphics[width=\linewidth]{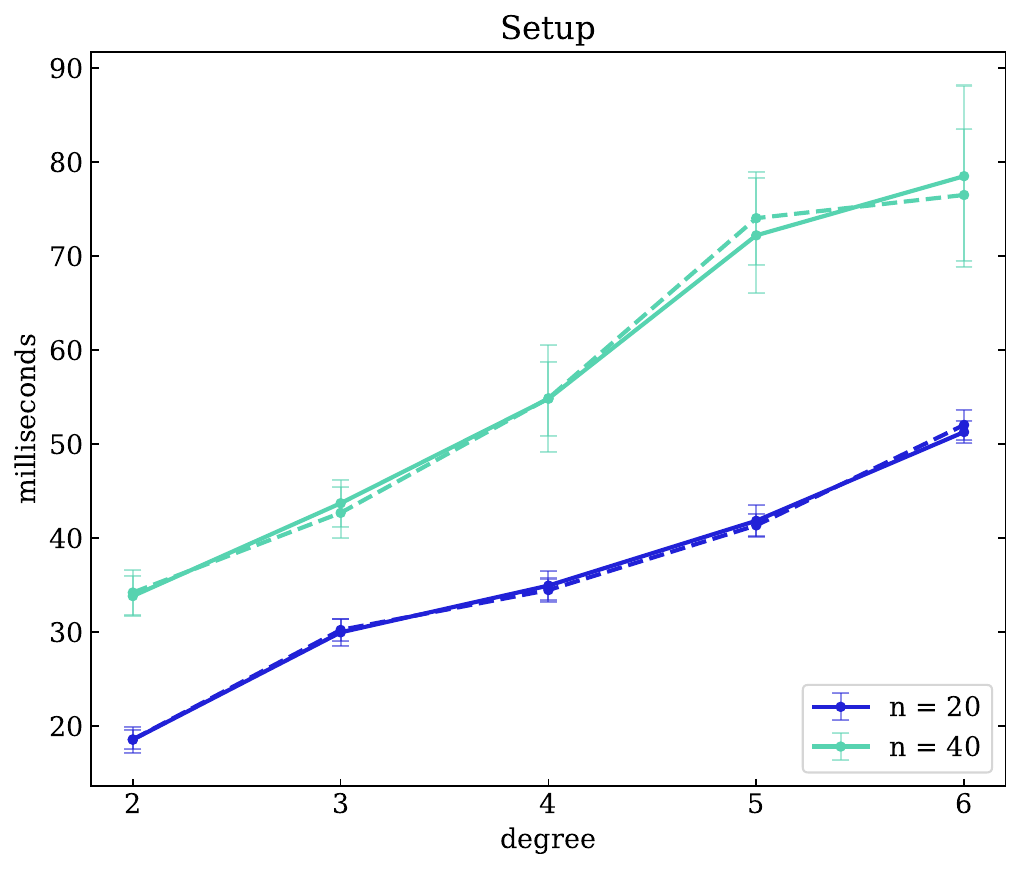}
        \caption{Setup.}
        \Description{Line graph of setup time in milliseconds against polynomial degree from 2 to 6, showing variance. For 20 clients, times rise from about 19 to 52 milliseconds; for 40 clients, they rise from about 34 to 78 milliseconds. The function-hiding and non-function-hiding lines nearly overlap.}
        \label{high:fig:setup}
    \end{subfigure}
    \hfill
    \begin{subfigure}[t]{0.48\linewidth}
        \centering
        \includegraphics[width=\linewidth]{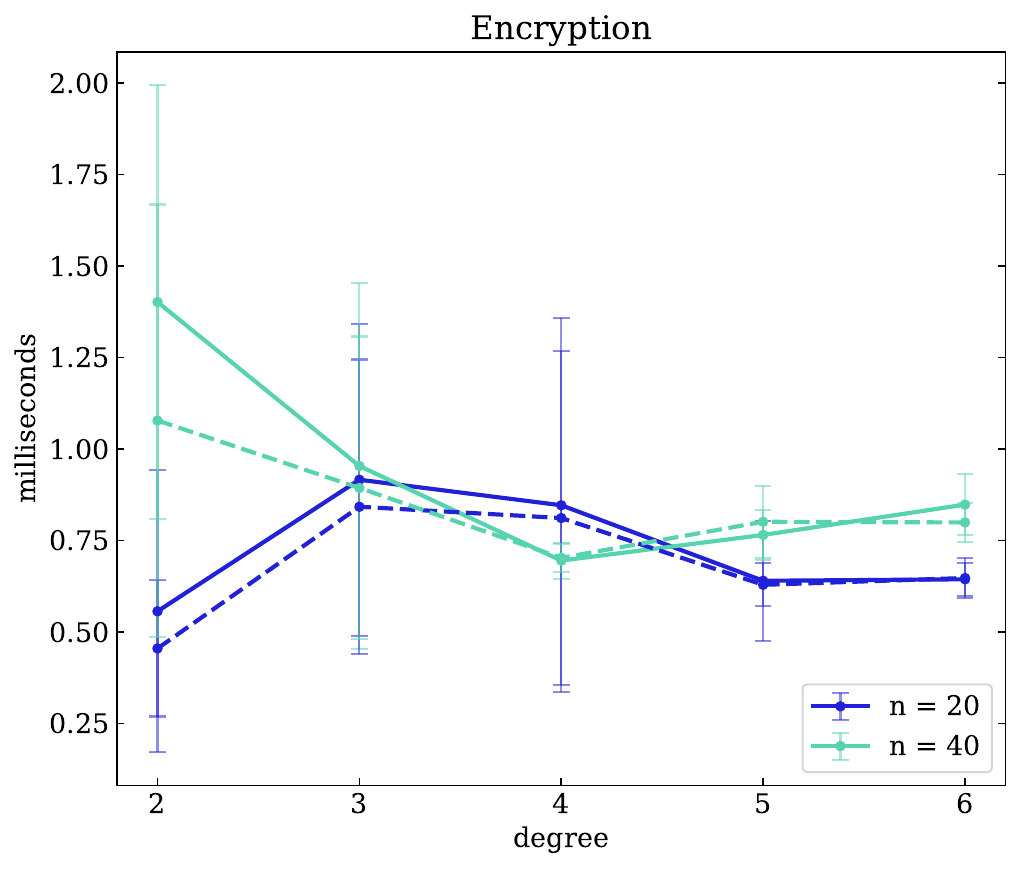}
        \caption{Encryption.}
        \Description{Line graph of encryption time in milliseconds against polynomial degree from 2 to 6, showing variance. Times fluctuate between about 0.45 and 1.4 milliseconds across the two client counts and scheme variants, without a clear increasing trend. Variance is particularly large at lower degrees.}
        \label{high:fig:encryption}
    \end{subfigure}

    \medskip

    \begin{subfigure}[t]{0.48\linewidth}
        \centering
        \includegraphics[width=\linewidth]{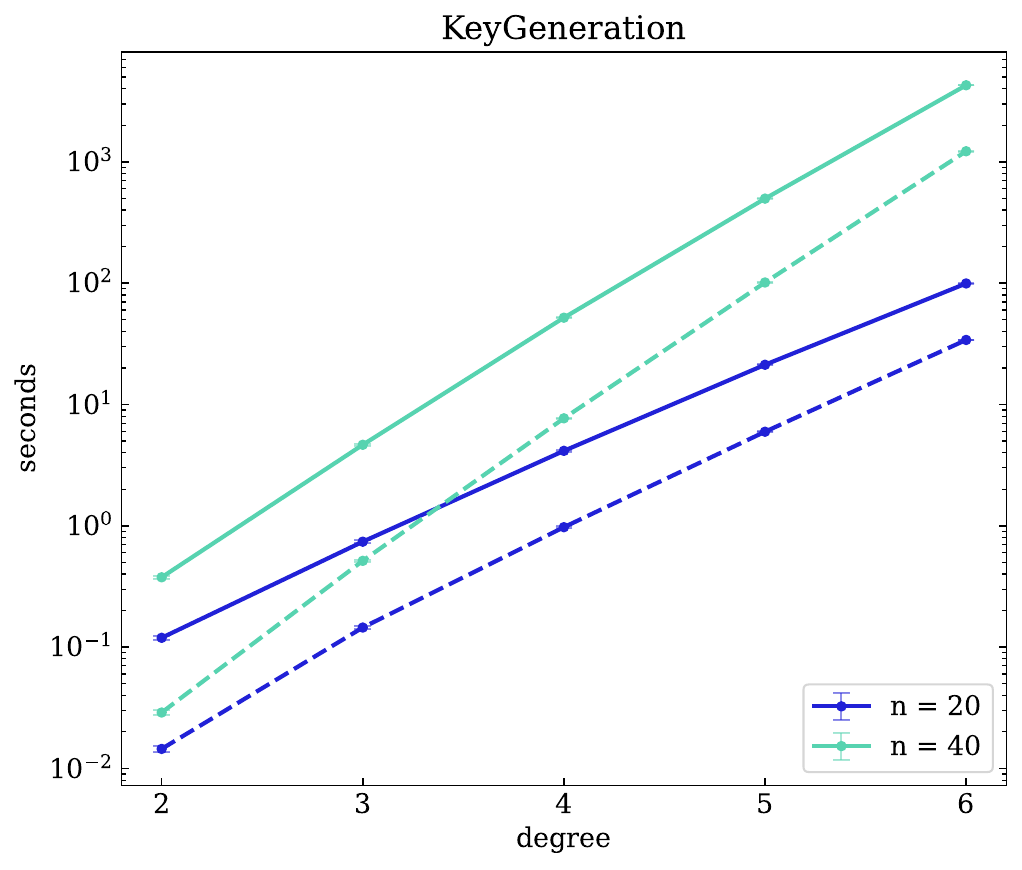}
        \caption{Key generation (log scale).}
        \Description{Line graph of key generation time in seconds on a logarithmic scale against polynomial degree from 2 to 6, showing variance. All four lines rise steeply. At degree 6, the times are approximately 34 and 100 seconds for 20 clients and 1,200 and 4,200 seconds for 40 clients, for the non-function-hiding and function-hiding variants respectively.}
        \label{high:fig:derivekey}
    \end{subfigure}
    \hfill
    \begin{subfigure}[t]{0.48\linewidth}
        \centering
        \includegraphics[width=\linewidth]{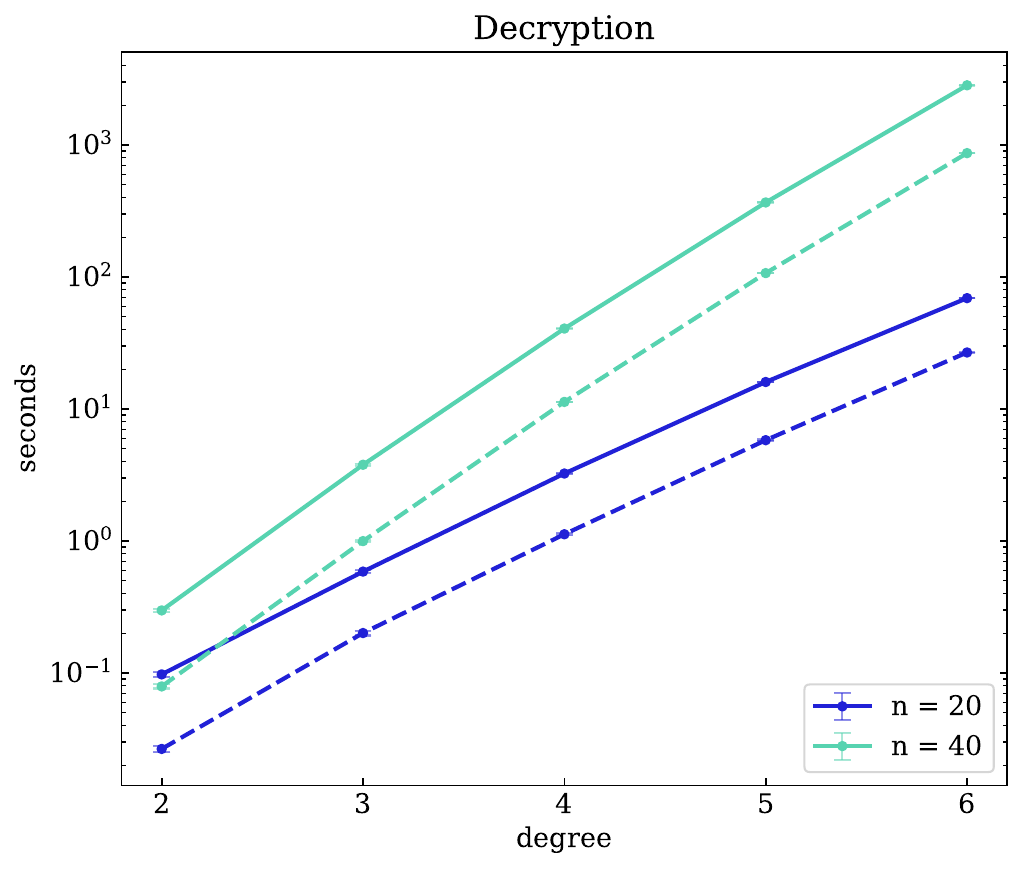}
        \caption{Decryption without search (log scale).}
        \Description{Line graph of decryption time in seconds on a logarithmic scale against polynomial degree from 2 to 6, showing variance. All four lines rise steeply. At degree 6, the times are approximately 27 and 70 seconds for 20 clients and 850 and 2,800 seconds for 40 clients, for the non-function-hiding and function-hiding variants respectively.}
        \label{high:fig:decryption}
    \end{subfigure}
    \caption{Runtime evaluation for the different algorithms. Solid lines describe the \acl{fh} variant and dashed lines the non-\acl{fh} variant. $\numCl$ is the number of clients, assuming $m = 1$.}
\end{figure}

The results, shown in \crefrange{high:fig:setup}{high:fig:decryption}, yield lower and upper bounds on the runtime of a \ac{pfh} scheme.
We assume a fixed input length, either $N = 20$ or $N = 40$ data points, and since the number of splits does not significantly affect our scheme, we show the results for a fully split data record.
That is, a vector of length $N$ is divided into $N$ single data points, which are distributed among $N$ clients, \ie the parameters of our construction are set as $n = N$ and $m = 1$.
We use randomly sampled vectors and coefficient sets, with $f = (\bot, f_{\priv})$ for the \ac{fh} version and $f = (f_{\pub}, \bot)$ for the non-\ac{fh} version.
The special case of \ac{nmife}, where only the constant term is hidden, \ie $f = (f_{\pub}, \coeff_0)$, does not introduce significant additional overhead.
Therefore, including \ac{dp} only requires sampling a noise value from the underlying noise distribution, which is a minor fraction of the total computation and thus negligible for the overall runtime.

Since the last decryption step, namely the final logarithm search, depends heavily on the final output, which is determined by the input vectors and function coefficients, we omit it here.
{If no assumptions can be made a priori about the output, the ranges of the inputs and function coefficients must be bounded to ensure that the logarithm search is feasible.
In particular, the range of the input values affects the bound, as they are multiplied up to $\degree$ times in the polynomial evaluation, which imposes a trade-off between the input range and the polynomial degree.
See \cref{high:rem:poly-bound} for a more detailed discussion of the bounds on the input and function coefficients.
We stress that the discrete logarithm search step is inherent in all current schemes for degree $\degree \geq 2$.}

As expected, \cref{high:fig:setup} shows that the setup is fast and linear in the degree.
The same holds for the encryption process (\cref{high:fig:encryption}), although its very short runtime causes measurement inaccuracies to become significant relative to the measured runtime, thereby obscuring the underlying linear scaling.
In contrast, the runtime of the key generation (\cref{high:fig:derivekey}) and decryption (\cref{high:fig:decryption}) increases exponentially with the degree, reflecting the exponential growth in the number of function coefficients.

In practice, it is often not necessary to capture the interactions between all attributes across different clients, but only between a few of them.
In these cases, the support of the function is known, \ie there are many publicly known zero coefficients, which can be treated as public zero coefficients in $\phfe$.
This improves the performance of $\phfe$ and thus of the overall construction.
{In \cref{high:sec:sparse}}, we include the runtime for the key generation (\cref{high:fig:derivekeySparse}) and decryption (\cref{high:fig:decryptionSparse}) for sparse polynomials, where the fraction of nonzero coefficients is set to either $20$ or $80$ percent, assuming all coefficients are public.

%% file: paper/ddh-als-plain.tex
\section{Single-Input Schemes}\label{high:sec:ddh-als-plain}
In this section, we briefly describe the public-key single-input \ac{ipfe} scheme of \cite{C:AgrLibSte16} based on the \ac{ddh} assumption, which is adaptively secure, \ie ciphertext and decryption key queries can be posed in any order.
A public-key single-input \ac{fe} scheme has a publicly known encryption key $\pek$, which allows an adversary to create ciphertexts on their own.
Keeping the key secret directly yields a secure private-key single-input \ac{fe} scheme. 

Let us briefly recall the underlying hard problem before presenting the concrete \ac{ipfe} scheme.

\begin{definition}[Decision Diffie-Hellman]\label{high:def:ddh}
    Let $\group$ be a cyclic group of prime order $p$ and $g$ a generator of $\group$. 
    The \acl{ddh} problem is to distinguish the distributions
    \begin{align*}
        D_0 &\coloneqq \{(g, g^a, g^b, g^{ab}) | a, b \samp \Z_p\},\\
        D_1 &\coloneqq \{(g, g^a, g^b, g^c) | a,b,c \samp \Z_p\}.
    \end{align*}
\end{definition}

\begin{construction}\label{high:const:ddh-als-plain}
    \leavevmode
    \begin{description}
        \item[$\als.\setup(1^\secparam, \funcFam{1, \{\attr, p\}}{1})$:] 
        Choose a cyclic group $\group$ with prime modulus $p > 2^{\secparam}$ with generators $g,h \in \group$, and proceed as follows.
        Sample $\vec s,\vec t \leftarrow \Z^{\attr}_p$ and compute $$h_{i} = g^{s[i]} h^{t[i]}$$ for all $i \in [\attr]$.
        Define $\msk = (s,t)$, $\pek = (g, h, \{h_{i}\}_{i\in [\attr]}) $, and $\pp = (\group)$.
        In the following, all algorithms implicitly get \mpk as input.
        \item[$\als.\keygen(\msk, \vec x)$:] To generate a key for a vector $\vec x \in \Z_p^{\attr}$,  compute and return $\dk_{\vec x} = (\vec x, \vec s_{\vec x},\vec t_{\vec x} ) = (\scalar{\vec s }{\vec x}, \scalar{\vec t}{\vec x})$.
        \item[$\als.\enc(\pek, \vec y)$:] To encrypt a message $\vec y \in \Z_p^{\attr}$, sample $\theta \in \Z_p$ and compute
                                    $$C=g^{\theta}, \quad  D = h^{\theta} \quad \{E_{i} = g^{{\vec y}[i]}\cdot h_{i}^{\theta}\}_{i \in [\attr]}.$$
                                    Return $\ct = (C, D, E_1, \dots E_{\attr})$.
        \item[$\als.\dec(\dk_{\vec x}, \ct_{\vec x})$:] Given  $\dk_{\vec x} = (\vec s_{\vec x}, \vec t_{\vec x} ),$ compute 
                                     $$z =  \frac{\prod_{i \in [\attr]} E_{i}^{\vec x[i]}}{C^{\vec s_{\vec x} }\cdot D^{\vec t_{\vec x}}}.$$
        
                        Then, calculate $r = \log_g(z)$ and return $r$.
    \end{description}
\end{construction}

To convert this scheme into a private-key \ac{ot} \ac{fh} \ac{mife} scheme for affine functions (\cref{high:const:ddh-als}), we first present a corresponding \ac{ot} \ac{fh} single-input \ac{fe} scheme and prove its security.
The main idea for achieving \ac{fh} is analogous to \cite{shz26}, who mask the function coefficients with random pads. 
To remove the randomness from the final evaluation, the inner product between the randomness and plaintext is included in the ciphertext.
This imposes a bound on the number of queried functions.
By swapping the encryption and decryption algorithms, which is possible due to the symmetry of the inner product, the bounds are switched and we thus obtain an \ac{ot} \ac{fh} \ac{fe} scheme.

\begin{construction}\label{high:const:single-input-fh-ddh}
    \leavevmode
    \begin{description}
        \item[$\setup(1^\secparam, \funcFam{1, \{\attr, p\}}{1})$:] 
        Run $$(\als.\msk, \allowbreak \als.\pek, \allowbreak  \als.\mpk)  \allowbreak \leftarrow \als.\setup(1^\secparam,  \allowbreak \funcFam{1, \{\attr+1, p\}}{1}).$$
        Sample $\bs\mask \leftarrow \Z_p^{\attr}$ and define $\als.\msk = (\vec s,\vec t)$, $\als.\pek = (g, h, \{h_{i}\}_{i\in [\attr]}) $, and $\als.\mpk = (\group)$.
        
        Return $\msk = (\bs\mask, \als.\pek)$, $\ek = (\bs\mask, \als.\msk)$, and $ \mpk = (\group, g, h)$.
        In the following, all algorithms implicitly get \mpk as input.
        \item[$\enc(\ek, \vec x)$:] For a message $\vec x \in \Z_p^{\attr}$, parse $\ek = (\bs\mask, \als.\msk)$. 
         Set $\hat{\vec x} = (\vec x + \bs \mask, 1)$, run
         $\als.\dk_{\vec x} \leftarrow \als.\keygen(\als.\msk, \hat{\vec x} )$ and return $\ct_{\vec x} = \als.\dk_{\vec x} $.
         \item[$\keygen(\msk, (\vec y, c_0))$:] For a function associated with a vector $\vec y \in \Z_p^{\attr}$ and constant $\coeff_0$, parse $\msk = (\bs\mask, \als.\pek)$. 
         Set $$\hat{\vec y} = (\vec y,  \allowbreak - \scalar{\vec y}{\bs \mask} + c_0)$$ and run 
         $\als.\ct_{\vec y} \leftarrow  \als.\enc(\als.\pek, \allowbreak  \hat{\vec y})$.

         Then return $\dk_{(\vec y, c_0)} = \als.\ct_{\hat{\vec y}}$.
        
       \item[$\dec(\dk_{(\vec y, c_0)}, \ct_{\vec x})$:] On input a decryption key  $\dk_{(\vec y, c_0)} = \als.\ct_{\hat{\vec y}}$ and a ciphertext~$\ct_{\vec x} =$
       $\als.\dk_{\vec x}$,    
       return $$y \leftarrow \als.\dec(\als.\dk_{\vec x}, \allowbreak \als.\ct_{\hat{\vec y}}).s$$
    \end{description}
\end{construction}
 
It is easy to see that the correctness follows directly from the correctness of \cref{high:const:ddh-als-plain}.

\begin{theorem}\label{high:theo:singel-input-fh-ddh}
     \Cref{high:const:single-input-fh-ddh} is semi-adaptive $\ot$-$\fh$-$\ind$-secure for the family of affine functions $\funcFam{1, \{\attr, p\}}{1}$, provided that \als (\cref{high:const:ddh-als-plain}) is adaptively $\ind$-secure for affine functions $\funcFam{1, \{\attr+1, p\}}{1}$.
\end{theorem}

We show the security in four games, which we describe next. 
\begin{description}
    \item[Game $\game{\beta}$:] For $\beta \in \{0,1\}$, this describes the original experiments $\fh$-$\ind_{\beta}^{\fe}(\secparam, 1, \adv)$.
    \item[Hybrid game $\hybrid{1}$:]  This is the same as Game $\game{0}$ except that $\hat{\vec x} = (\bs \mask, 1)$ and $\hat{\vec y} = (\vec y^0, - \scalar{\vec y^0}{\bs\mask - \vec x^0} + c_0^0)$.
    \item[Hybrid game $\hybrid{2}$:] This game is the same as  hybrid game $\hybrid{1}$, except that $\hat{\vec y} = (\vec y^1, - \scalar{\vec y^1}{\bs\mask - \vec x^1}+ c_0^1)$.
\end{description}

The proof of \cref{high:theo:singel-input-fh-ddh} concludes with the proofs of the Lemmas \ref{high:lem:ddh:g0-h1} through \ref{high:lem:ddh:h2-g1}.

\begin{lemma}\label{high:lem:ddh:g0-h1}
    For any \ppt adversary \adv, $\advantage_{\adv}^{\game{0} \leftrightarrow \hybrid{1}}(\lambda) = 0$.
\end{lemma}

\begin{proof}
    The lemma follows through a distributional argument. 
    As $\bs\mask \samp \Z_p^{\attr  }$, it holds that $(\xb^0 + \bs \mask, 1)$ is distributed identically to $(\bs \mask, 1)$, so the change in $\ct^{(1)}$ cannot be detected.
    By the same argument, the change in $\hat{\vec y}$ cannot be detected.
    By construction, the view of the adversary does not change, so the two games are indistinguishable.
\end{proof}

\begin{lemma}\label{high:lem:ddh:h1-h2}
    For any \ppt adversary \adv, there exists a \ppt adversary \bdv such that $\advantage_{\adv}^{\hybrid{1} \leftrightarrow \hybrid{2}}(\lambda) \leq  \advantage_{\bdv}^{\als}(\lambda).$ 
\end{lemma}

\begin{proof}
    The only change between $\hybrid{1}$ and $\hybrid{2}$ is in the construction of $\hat{\vec y}$.
    Since the ciphertexts $\ct$ are validly constructed  decryption keys of \als with vector length  $\attr + 1$ in either $\hybrid{1}$ or $\hybrid{2}$, it remains to show that the oracle queries of $\bdv$ are admissible. 
    It is easy to see that  $\scalar{(\bs \mask, 1)}{\hat{\vec y}} = \scalar{\vec y^{0}}{\vec x^{0}} + c_0^0$ in  $\hybrid{1}$ and $\scalar{(\bs \mask, 1)}{\hat{\vec y}} = \scalar{\vec y^{1}}{\vec x^{1}} + c_0^1$ in $\hybrid{2}$.
    But those are the same by admissibility of \adv.
\end{proof}

\begin{lemma}\label{high:lem:ddh:h2-g1}
    For any \ppt adversary \adv, $\advantage_{\adv}^{\hybrid{2} \leftrightarrow \game{1}}(\lambda) = 0$.
\end{lemma}

\begin{proof}
This follows from the same argument as in \cref{high:lem:ddh:g0-h1}.
\end{proof}

%% file: paper/ddh-mife-proof.tex
\section{Security of Construction~\ref{high:const:ddh-als}\label{high:sec:sec-ddh-mife}}
The idea of proving the security of \cref{high:thm:secddhMIFE} is similar to~\cite{PKC:DatOkaTom18,shz26}.

\begin{theoremrep}
    \cref{high:const:ddh-als} is semi-adaptive $\ot$-$\fh$-$\ind$-secure for the class of affine functions $\funcFam{\numCl, \{\attr, p\} }{1}$, provided that \cref{high:const:single-input-fh-ddh} is semi-adaptive $\ot$-$\fh$-$\ind$-secure for $\funcFam{1, \{\attr, p\}}{1}$.
\end{theoremrep}

\begin{proof}
    \Cref{high:thm:secddhMIFE} can be proven following a sequence of games, which we describe next.
    \begin{description}
        \item[Game $\game{\beta}$:] For $\beta \in \{0,1\}$, this describes the original experiments $\fh$-$\ind_{\beta}^{\fe}(\secparam, 1, \adv)$.
        \item[Hybrid game $\hybrid{\kappa}$:]$(\kappa \in [\numCl])$
              This is the same as $\hybrid{\kappa-1}$, with $\hybrid{0} \coloneqq \game{0}$, except that client $\kappa$ encrypts $\xb_{\kappa}^{1}$ instead of $\xb_{\kappa}^{0}$ and during $\keygen$, $\hat{\yb}_{\kappa}$ is set as
              $$\hat{\yb}_{\kappa} = (\yb_\kappa^{1}, - \scalar{\yb_\kappa^{1}}{\bs\mask_{\kappa}} + \alpha_i'),$$ where $\alpha_i' \coloneqq \alpha_i +\scalar{\xb_{\kappa}^{0}}{\yb_\kappa^{0}} - \scalar{\xb_{\kappa}^{1}}{\yb_\kappa^{1}}.$
    \end{description}
    \Cref{high:lem:sec-ddh-mife} shows that an adversary has negligible advantage in distinguishing $\hybrid{\kappa-1}$ and $\hybrid{\kappa}$, provided that \cref{high:const:single-input-fh-ddh} is semi-adaptive $\ot$-$\fh$-$\ind$-secure.
    The only difference between $\hybrid{\numCl}$ and $\game{1}$ is that $\alpha_i'$ is added instead of a freshly sampled $\alpha_i$ fulfilling $\sum_{i \in [\numCl]} \alpha_i= \coeff^{1}$.
    However, by design, it holds that $$\sum_{i \in [\numCl]} \alpha_i' = \sumN \alpha_i +\scalar{\xb_{i}^{0}}{\yb_i^{0}} - \scalar{\xb_{i}^{1}}{\yb_i^{1}} = \coeff^1$$ and as $\alpha_i$ is randomly sampled, the distribution of $\alpha_i'$ is the same as if they had been freshly sampled.
\end{proof}

\begin{lemma}\label{high:lem:sec-ddh-mife}
    Let $\ifefull$ be an instance of \cref{high:const:single-input-fh-ddh}.
    Then for any \ppt adversary $\adv$ trying to distinguish between $\hybrid{\kappa-1}$ and $\hybrid{\kappa}$, $\kappa \in [\numCl]$, there exists a \ppt adversary $\bdv$ such that $\advantage_{\adv}^{\hybrid{\kappa-1}\leftrightarrow \hybrid{\kappa}}(\secparam) \leq \advantage_{\bdv}^{\ife}(\secparam)$.
\end{lemma}

\begin{proof}
    Let $\bdv$ be an adversary against the semi-adaptive $\ot$-$\fh$-$\ind$ security of $\ife$, \ie \cref{high:const:single-input-fh-ddh}, and $\adv$ an adversary distinguishing between $\hybrid{\kappa-1}$ and $\hybrid{\kappa}$ for a fixed $\kappa \in [\numCl]$.
    Then $\bdv$ can simulate $\adv$'s view as follows.

    Upon receiving $\MS$ from $\adv$, $\bdv$ extracts $(\xb_{\kappa}^{0}, \xb_{\kappa}^{1}, \kappa)$ and submits $(\xb_{\kappa}^{0}, \xb_{\kappa}^{1})$ as their own message pair to their oracle to obtain $\ipp = (\group, g, h)$ and $\ct =: \ct_{\kappa}$.
    Let $\isetup(\cdot, \cdot; \group, g, h)$ be the setup algorithm of \cref{high:const:single-input-fh-ddh} that takes $\group, g$ and $h$ as fixed inputs, but calculates everything else according to the $\isetup$ algorithm.
    For all $i \in [\numCl]\setminus \{\kappa\}$, $\bdv$ runs $(\msk_i, \eki, \pp_i) \gets \isetup(1^\secparam, \funcFam{1, \{\attr, p\}}{1}; \group, g, h)$ and computes
    \begin{align*}
        \ct_i = \left\{ \begin{array}{ll}
                            \ienc(\ek_i, \xb_i^{ 1}) & i < \kappa, \\
                            \ienc(\ek_i, \xb_i^{ 0}) & i > \kappa.
                        \end{array} \right.
    \end{align*}
    $\bdv$ hands $\{\ct_{i}\}_{i \in [\numCl]}$ and $\pp = \{\group, g, h\}$ to $\adv$.

    Whenever $\adv$ poses a decryption key query $((\yb^0, \coeff^0), (\yb^1, \coeff^1))$, $\bdv$ parses $\yb^{b} = (\yb_1^b, \dots, \yb_{\numCl}^b), b \in \{0,1\}$ and samples $\alpha_i \sampleuniform \Z_p$ such that $\sumN \alpha_i = \coeff^0$.
    For all $i \leq \kappa$, they set $$\alpha_i' = \alpha_i +\scalar{\xb_{i}^{0}}{\yb_i^{0}} - \scalar{\xb_{i}^{1}}{\yb_i^{1}}.$$

    Then, they query their own oracle for $((\yb^0_\kappa, \alpha_{\kappa}), (\yb^1_\kappa, \alpha_{\kappa}'))$ to receive $\idk =(\{E_j\}_{j \in [\attr + 1]}, C, D)$ and define $E_{\kappa, j} \coloneqq E_j$ for all $j \in [\attr + 1]$.
    To create the rest of the decryption key for $\adv$, $\bdv$ sets
    \begin{align*}
        \hat\yb_i = \left\{ \begin{array}{ll}
                                (\vec y_i^1, - \scalar{\vec y_i^1}{\bs\mask_i} + \alpha_i') & i < \kappa, \\
                                (\vec y_i^0, - \scalar{\vec y_i^0}{\bs\mask_i} + \alpha_i)  & i > \kappa,
                            \end{array} \right.
    \end{align*}
    and calculates $E_{i,j} = g^{\hat\yb_i[j]}C^{s_{i,j}}D^{t_{i,j}}$ for all $i \in [\numCl]\setminus\{\kappa\}, j \in [\attr +1]$.
    They return $(\{E_{i,j}\}_{i \in [\numCl], j \in [\attr+1]}, C, D)$ to $\adv$.

    Note that $\pp_i = \ipp$ by design, so the public parameters are shared and running $\isetup$ for all $i \in [\numCl]\setminus\{\kappa\}$ is exactly the setup of \cref{high:const:ddh-als} per individual client.
    In addition, the individual encryption algorithms of \cref{high:const:ddh-als} are exactly $\ienc$.
    To generate the decryption key, we have that $$C^{s_{i,j}}D^{t_{i,j}}= g^{\theta s_{i,j} }h^{\theta t_{i,j}} = h_{i,j}^\theta$$ by definition of $h_{i,j}$.
    Thus, $\bdv$ perfectly simulates $\adv$'s view as all components are generated accordingly.
    Lastly, $\bdv$ is admissible with respect to its own oracle as all of their function queries fulfill \cref{higher:eq:admissibility} by design, concluding the lemma.
\end{proof}

%% file: paper/fig-sparse.tex
\section{Experiments on Sparse Polynomials}\label{high:sec:sparse}
\begin{figure}[H]
    \centering
    \begin{subfigure}[t]{0.48\linewidth}
        \centering
        \includegraphics[width=\linewidth]{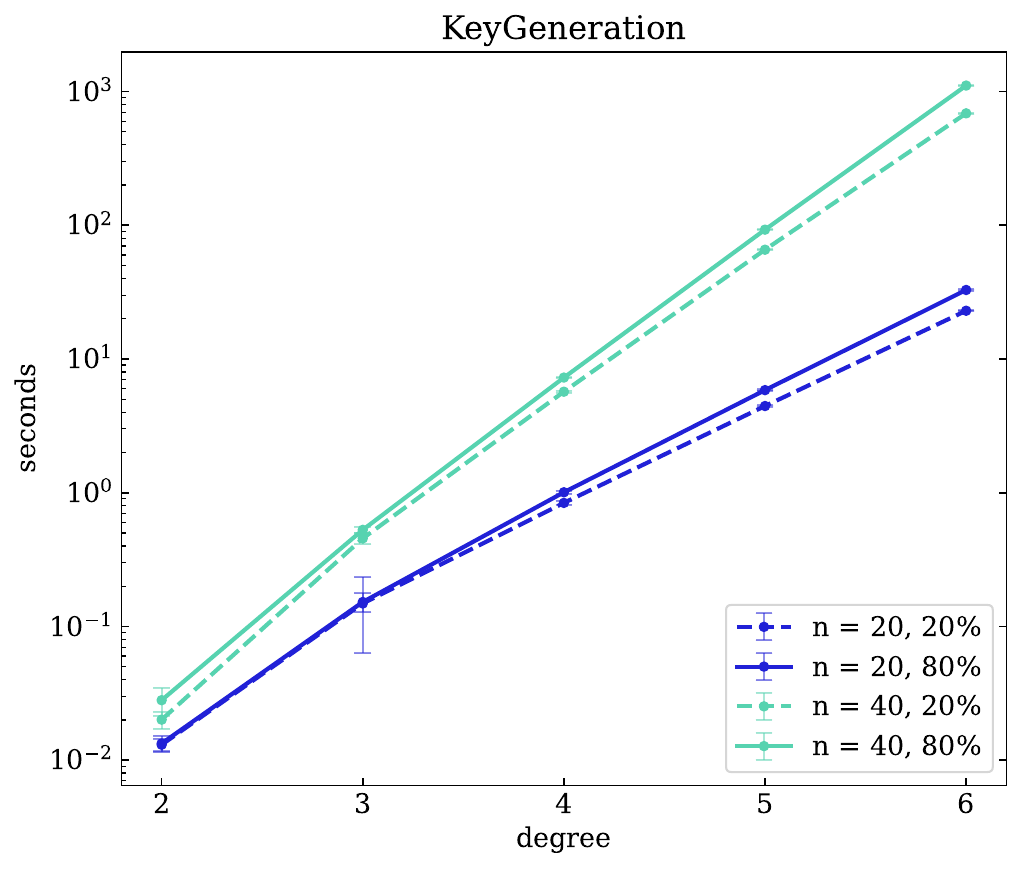}
        \caption{Key generation (log scale).}
        \Description{Line graph of sparse-polynomial key generation time in seconds on a logarithmic scale against polynomial degree from 2 to 6, showing variance. Times increase steeply for both client counts and coefficient densities. At degree 6, times are roughly 23 and 33 seconds for 20 clients and 700 and 1,100 seconds for 40 clients, for 20 and 80 percent nonzero coefficients respectively.}
        \label{high:fig:derivekeySparse}
    \end{subfigure}
    \hfill
    \begin{subfigure}[t]{0.48\linewidth}
        \centering
        \includegraphics[width=\linewidth]{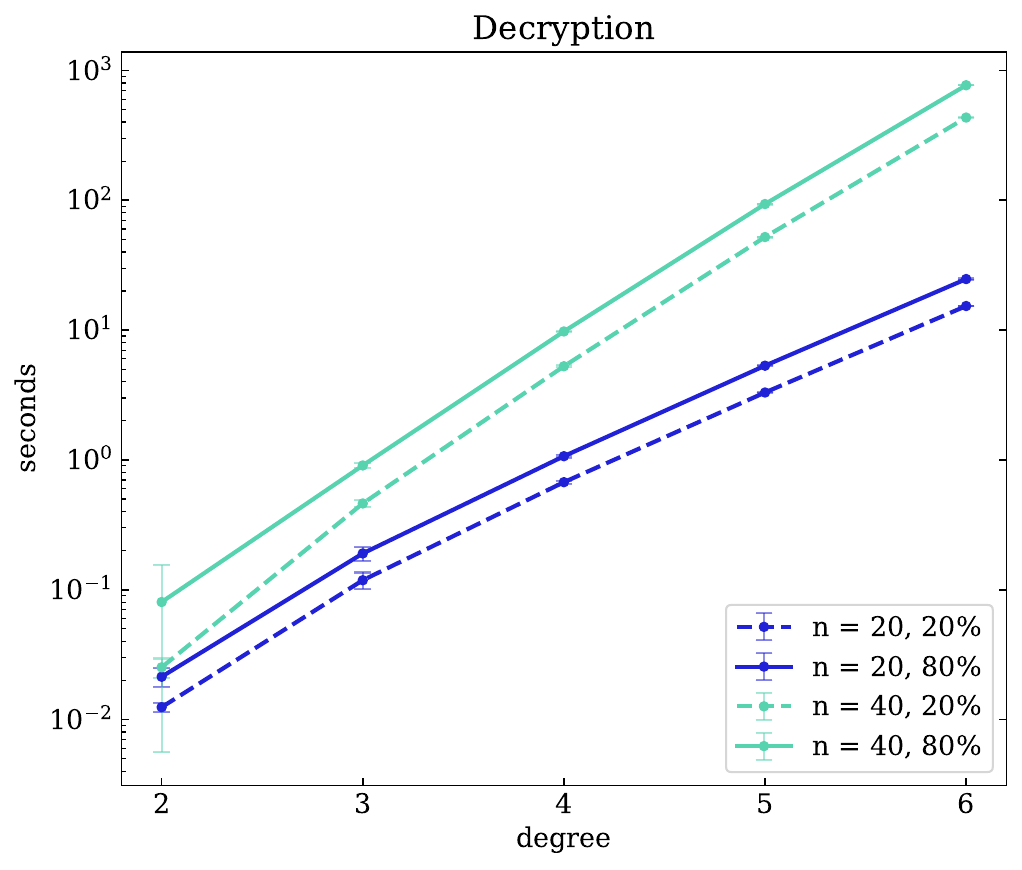}
        \caption{Decryption without search (log scale).}
        \Description{Line graph of sparse-polynomial decryption time in seconds on a logarithmic scale against polynomial degree from 2 to 6, showing variance. Times increase steeply for both client counts and coefficient densities. At degree 6, times are roughly 16 and 26 seconds for 20 clients and 440 and 780 seconds for 40 clients, for 20 and 80 percent nonzero coefficients respectively.}
        \label{high:fig:decryptionSparse}
    \end{subfigure}
    \caption{Runtime for key generation and decryption of sparse polynomials. $\numCl$ describes the number of clients, assuming $m = 1$. Solid lines describe $80$ percent nonzero coefficients and dashed lines $20$ percent.}
\end{figure}

In \cref{high:fig:derivekeySparse} and \cref{high:fig:decryptionSparse}, we include the runtime for the key generation and decryption process for sparse polynomials, where the fraction of nonzero coefficients is set to either $20$ (dashed lines) or $80$ percent (solid lines), assuming all coefficients are public.
For better comparability, we set nonzero coefficients only for the highest-degree monomials.
{Within these monomials, we choose the nonzero coefficients randomly for each experiment. We expect that a structured choice, \eg as found in \acl{ppml}, would yield even better performance.}

